\documentclass[]{pasj02} 
\draft
\usepackage[switch,mathlines]{lineno} 
\usepackage{url}
\usepackage[normalem]{ulem}

\jyear{2024}
\Received{}
\Accepted{}

\begin{document} 

\title{Disentangling the Galactic Center X-ray Emission with XRISM}

\author{
Anje \textsc{Yoshimoto}\altaffilmark{1}\altemailmark\email{yaa\_yoshimoto@cc.nara-wu.ac.jp},\,\,\orcid{0009-0003-5112-7626}
Masayoshi \textsc{Nobukawa}\altaffilmark{2},\,\,\orcid{0000-0003-1130-5363}
 Katsuji \textsc{Koyama}\altaffilmark{3},\,\,
 Shigeo \textsc{Yamauchi}\altaffilmark{4},\,\,
  Hideki \textsc{Uchiyama}\altaffilmark{5},\,\,\orcid{0000-0003-4580-4021}
 Kumiko K. \textsc{Nobukawa}\altaffilmark{6},\,\,\orcid{0000-0002-0726-7862}
 Kaya \textsc{Mori}\altaffilmark{7},\,\,\orcid{0000-0002-9709-5389}
 Yuma \textsc{Aoki}\altaffilmark{6},\,\,
  Hironori \textsc{Matsumoto}\altaffilmark{8,9},\,\,
and Yoshitomo \textsc{Maeda}\altaffilmark{10}\,\,\orcid{0000-0002-9099-5755}
}
\altaffiltext{1}{Graduate School of Humanities and Sciences, Nara Women's University, Kitauoyanishimachi, Nara, Nara 630-8506, Japan}
\altaffiltext{2}{Faculty of Education, Nara University of Education, Takabatake-cho, Nara 630-8528, Japan}
 \altaffiltext{3}{Department of Physics, Graduate School of Science, Kyoto University, Kitashirakawa-oiwake-cho, Sakyo-ku, Kyoto 606-8502, Japan}
 \altaffiltext{4}{Faculty of Science, Nara Women's University, Kitauoyanishimachi, Nara, Nara 630-8506, Japan}
\altaffiltext{5}{Faculty of Education, Shizuoka University, 836 Ohya, Suruga-Ku, Shizuoka 422-8529, Japan}
\altaffiltext{6}{Faculty of Science and Engineering, Kindai University, 3-4-1, Kowakae, Higashi-Osaka 577-8502, Japan}
\altaffiltext{7}{Columbia Astrophysics Laboratory, Columbia University, 550 West 120th Street, New York, NY 10027, USA}
\altaffiltext{8}{Department of Earth and Space Science, Graduate School of Science, Osaka University, 1-1 Machikaneyama-cho, Toyonaka, Osaka 560-0043, Japan}
\altaffiltext{9}{The Forefront Research Center, Graduate School of Science, Osaka University, 1-1 Machikaneyama-cho, Toyonaka, Osaka 560-0043, Japan}
\altaffiltext{10}{Institute of Space and Astronautical Science (ISAS), Japan Aerospace Exploration Agency (JAXA), Sagamihara, Kanagawa 252-5210, Japan}


\maketitle

\begin{abstract}

We present the first quantitative decomposition of the Galactic Center X-ray Emission (GCXE) using high-resolution spectroscopy with XRISM's Resolve and Xtend instruments, targeting a region $\timeform{9.6'}$ west of Sagittarius A* (Sgr A$^{\star}$) uncontaminated by bright X-ray binaries or diffuse emission. By measuring Doppler shifts and line broadening with a velocity precision of 50~km\,s$^{-1}$, we disentangle the GCXE into contributions from magnetic cataclysmic variables (mCVs), non-magnetic cataclysmic variables (non-mCVs), coronally active binaries (ABs), and diffuse plasma components. 
Our empirical spectral modeling and fitting to the XRISM spectra indicate that X-ray active stars (XASs) dominate the 2\,--\,10~keV GCXE surface brightness, with non-mCVs, mCVs, and ABs contributing $\sim\,45$\%, $\sim\,34$\%, and $\sim\,11$\%, respectively. 
For the first time, we constrain the velocity structures of these populations, finding a Doppler shift and broadening velocity of $>\,400$~km\,s$^{-1}$ for mCVs and a Doppler broadening of $\sim\,300$~km\,s$^{-1}$ for non-mCVs. However, the XAS model alone cannot reproduce the narrow Fe\,{\sc xxv}-He${\alpha}$ complex, leaving significant residuals. 
Introducing an additional diffuse plasma component modeled as a recombining plasma (RP), accounting for $\sim\,10\%$ of the total 2\,--\,10~keV surface brightness, with electron temperature $\sim\,1.7$~keV, ionizing temperature $>\,5$~keV, and abundance $>\,1.5$ solar yields a statistically significant improvement in fitting the residuals. 
The inferred thermal energy ($\sim\,10^{52}$~erg for a 100~pc region) suggests that the RP was formed via thermal conduction, adiabatic expansion, and photoionization from large-scale energy injection, such as multiple supernovae or past outbursts from Sgr A$^{\star}$. 
Our results demonstrate that high-resolution X-ray spectroscopy can robustly distinguish point-source and diffuse contributions to the GCXE, providing new constraints on the physical state and origin of the hot plasma in the GC.

\end{abstract}


\section{Introduction}

The Galactic Center X-ray Emission (GCXE) is concentrated in the
Galactic Center (GC) region
($\lvert l \rvert \lesssim \timeform{1.0D}$,
$\lvert b \rvert \lesssim \timeform{0.5D}$),
with an X-ray luminosity of $\sim10^{37}$~erg\,s$^{-1}$
(e.g., \cite{Koyama1989_Nature, Yamauchi1993_ApJ, Uchiyama2013_PASJ}).
Its spectrum exhibits three prominent iron lines:
Fe\,{\sc i}-K$\alpha$, Fe\,{\sc xxv}-He$\alpha$,
and Fe\,{\sc xxvi}-Ly$\alpha$
\citep{Koyama1996_PASJ, Koyama2007_PASJ, Yamauchi2009_PASJ}.
The neutral iron line can originate from X-ray point sources
and fluorescence in cold matter (CM), including X-ray reflection
nebulae (XRNe) illuminated by past outbursts of Sagittarius A*
(hereafter Sgr A$^{\star}$)
\citep{Koyama1996_PASJ, Nobukawa2011_ApJL}.
The highly ionized iron lines, the focus of this study,
probe the hot plasma producing the GCXE.

Whether the GCXE can be fully explained by a superposition of
X-ray active stars (XASs) has long been debated.
The main candidates in the 2\,--\,10~keV band are magnetic
cataclysmic variables (mCVs), non-magnetic cataclysmic variables
(non-mCVs), and coronally active binaries (ABs)
\citep{Revnivtsev2009_Nature, Warwick2014_MNRAS}.
The mCV and non-mCV populations are primarily represented by
intermediate polars (IPs) and dwarf novae (DNe), respectively.
The DNe exhibit larger Fe-line equivalent widths (EWs)
\citep{Xu2016_ApJ}.

Using a 1~Ms Chandra observation,
\citet{Revnivtsev2007_AA} resolved 10\,--\,40\% of the GCXE
into point sources with
$L_{2\text{--}10~{\text{keV}}}\,>\,10^{31}$~erg\,s$^{-1}$
and suggested that fainter XASs could explain the remaining emission.
Whether XASs reproduce the detailed GCXE spectrum, however,
requires spectroscopic tests.
Suzaku studies found that non-mCVs dominate the XAS contribution,
but the combined XAS model underpredicts the EWs of the three iron lines
\citep{Nobukawa2016_ApJ}.
The highly ionized iron-line excess suggests an additional diffuse
plasma component, even if XASs dominate the total emission.
Such a component has been discussed in connection with
old to intermediate-aged supernova remnants (SNRs)
\citep{Nakashima2013_ApJ, Nobukawa2016_ApJ,
Nobukawa2021_PASJ, Koyama2024_ApJ}.

The limited energy resolution of CCD spectra restricted previous
diagnostics mainly to iron-line intensity ratios and EWs,
leaving degeneracies in the XASs and diffuse plasma contributions.
The microcalorimeter aboard the X-Ray Imaging and Spectroscopy Mission
(XRISM; \cite{Tashiro2025_PASJ}) enables measurements of
line fine structures, Doppler shifts, and broadening,
providing additional diagnostics for separating these components.
We use XRISM performance verification (PV) observations of the GC
to quantify the XAS contributions and constrain any additional
plasma component, focusing on the Fe\,{\sc xxv}-He$\alpha$ complex
and Fe\,{\sc xxvi}-Ly$\alpha$ doublet.

Section~\ref{sec:observation} describes the observations and data reduction.
Section~\ref{sec:analysis} presents the XAS models and spectral fits,
including velocity structures and additional diffuse components.
Section~\ref{sec:discussion} discusses the component contributions
and the physical properties and origin of the diffuse plasma.
Section~\ref{sec:conclusion} summarizes our results.

\section{Observation and data reduction} \label{sec:observation}

\begin{figure*}[ht!]
 \begin{center}
\includegraphics[width=7cm,angle=270]{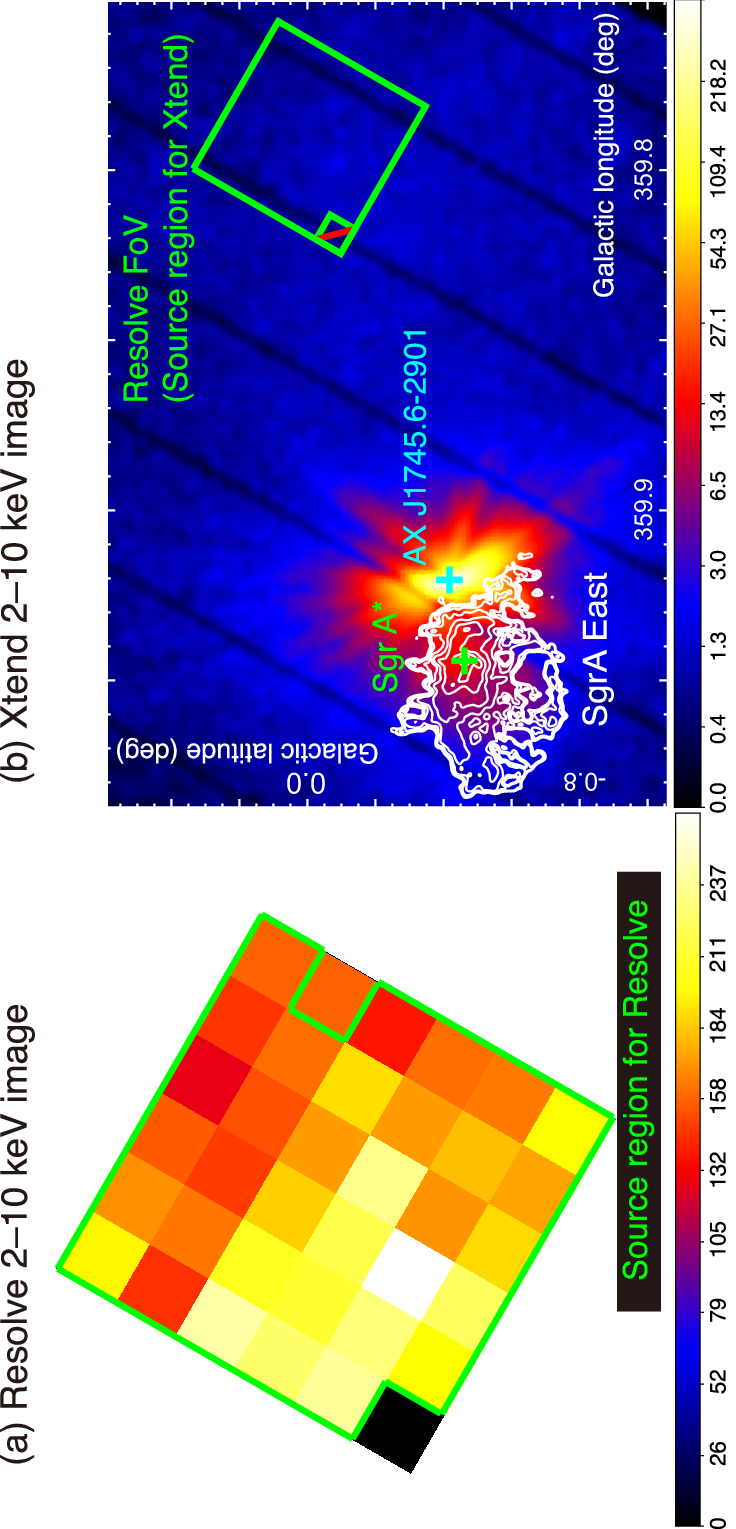}
 \end{center}
\caption{(a) Resolve image in 2\,--\,10~keV band with the source (green) region. 
The color scale indicates counts per pixel.
The detector is composed of 6 by 6 pixels ($1~{\text{pixel}}\,\sim\,\timeform{30''}$).
The black-filled pixel represents the calibration pixel (Pixel 12), which is shown at the corner in the image but is physically located elsewhere.
The green line indicates the range of pixels we used, which excludes pixels 12 and 27. 
(b) Xtend sky image in 2\,--\,10~keV band. 
The Xtend image was smoothed with a Gaussian kernel of $\sigma\,=\,3.0~\text{pixel}\,(=\,\timeform{5.3''})$.
The color scale indicates counts per pixel.
The square region shown with a green line delineates the Resolve FoVs ($\timeform{3'}\,\times\,\timeform{3'}$), and the red diagonal line indicates calibration pixel 12 in Resolve. We overlapped the VLA 4.81~GHz contours of Sagittarius A East obtained from the NRAO archive ⟨\url{https://www.vla.nrao.edu/astro/archive/pipeline/position/J174535.6-285839/}⟩ in white. Green and cyan cross points indicate the central positions of Sgr A$^{\star}$ and AX J1745.6--2901.  
Alt text: Two X-ray images obtained with Resolve and Xtend, respectively.
\label{fig:image}}
\end{figure*}


XRISM observed a part of the GC region on 2024 August 28 (ObsID: 300046010) with the aim point at $(\alpha, \delta)_{\rm J2000.0}=(\timeform{17h45m07.3s}, \timeform{-29D06'55''})$, or $(l, b)=(\timeform{359.790D}, \timeform{-0.001D})$.
This region is $\timeform{9.6'}$ west of Sgr A$^{\star}$ and is a ``clean'' region, uncontaminated by bright X-ray binaries and diffuse X-ray emission such as XRNe.
Therefore, it is the best position to investigate the pure GCXE. 

XRISM is equipped with two primary instruments: the soft X-ray spectrometer Resolve \citep{Ishisaki2025_JATIS, Kelly2025_JATIS} and the soft X-ray Imager Xtend \citep{Noda2025_PASJ}.
Resolve is an X-ray micro-calorimeter and covers a $\timeform{3.1'}\,\times\,\timeform{3.1'}$ field of view (FoV) with a 6-by-6 pixel array, along with a calibration pixel.
The energy range is 1.7\,--\,12~keV due to the Gate Valve being closed during this observation.
The Gate Valve is made with a $\sim\,270~\rm{\mu m}$ beryllium window \citep{Midooka2021_JATIS}, which significantly reduces the sensitivity to soft X-rays below 1.7~keV.
A key characteristic of Resolve is its energy resolution, which reached $\sim$\,4.5~eV FWHM in full width at half-maximum (FWHM) 6~keV during post-launch performance verification \citep{Porter2025_JATIS}.
In contrast, Xtend is an X-ray CCD camera specialized for wide-field observations, with a $\timeform{38'}\,\times\,\timeform{38'}$ FoV and four CCDs.
The energy range of this instrument is 0.4\,--\,12~keV, and the energy resolution is $\sim$ 170~eV at 6~keV in FWHM \citep{Uchida2025_PASJ}.

We use HEAsoft version  6.36 (HEASARC 2014) and calibration database version 13 (released on 2026 March 15) for the reductions. We reprocessed the event list with the XRISM pipeline ({\tt xapipeline}) using the latest CALDB version.
Periods of the Earth's eclipse and sunlit Earth's limb, and South Atlantic Anomaly (SAA) passages were excluded from the cleaned event file. 

For the Resolve data, we incorporated data from a ${}^{55}\text{Fe}$ filter-wheel source to optimize the gain calibration \citep{Shipman2025_JATIS, Maeda2025_JATIS}.
In data reduction, we applied additional screening for proximity and rise time to the Resolve data, following the XRISM quick start guide (version 3.2, dated 2025 December 4).
We adopted only high-resolution primary events and excluded the calibration pixel (Pixel 12) as well as Pixel 27, which has insufficient gain correction.
The exposure time after the screening is 111.8~ks. 
The spectrum and the X-ray detector image in the energy range of 2\,--\,10~keV (the left panel of figure \ref{fig:image}) were made from these cleaned events.
We generated a redistribution matrix file (RMF) with {\tt rslmkrmf} task of ``L'' size.

Xtend was operated in the full-window mode.
We excluded the calibration sources from the cleaned event file.
The image of the 2\,--\,10~keV band was made from these events (the right panel of figure \ref{fig:image}). For extracting a spectrum, a $\timeform{3'}\,\times\,\timeform{3'}$ rectangular area with a rotation of $\timeform{271.5D}$ was defined, excluding the region corresponding to the calibration pixel (Pixel 12) to align the extraction area with Resolve’s FoV.
The net exposure time is 111.8~ks. The RMF file was generated by the {\tt xtdrmf} task.

The auxiliary response files (ARFs) for each instrument were generated using {\tt xaarfgen}.
Given the extended spatial profile of the GCXE, we assumed a uniform surface brightness distribution within a radius of $\timeform{6'}$ from the aim point.

We performed spectral analysis using XSPEC version 12.15.1 \citep{Arnaud1996_XSPEC}, using the Cash statistic ({\it C}-statistic; \cite{Cash1979_ApJ}) for parameter estimation.
We adopted the solar abundance table from \citet{Anders1989_Abundances} to align with the reference model (see section \ref{subsec:XASmodel}).
We use an energy range of 2\,--\,10~keV for our spectral analysis of both Resolve and Xtend data.
The errors hereafter are at the $1\sigma$ (68.3\%) confidence level.

As shown in figure \ref{fig:image}, the SNR Sagittarius A East (Sgr A East) and the transient source AX J1745.6$-$2901 are located near the Resolve FoV. 
Using their Xtend fluxes, we evaluated their contributions to the Resolve FoV with {\tt heasim} simulations. 
The contributions from Sgr A East and AX J1745.6$-$2901 are estimated to be $\sim\,0.01\%$ and $\sim\,1.6\%$, respectively, and can therefore be neglected.

\section{Analysis and results} \label{sec:analysis}
We generated the Xtend and Resolve spectra in the same sky region.
In the iron line energy band, we detected the three lines from Fe\,{\sc i}-K$\alpha$, Fe\,{\sc xxv}-He$\alpha$, and Fe\,{\sc xxvi}-Ly$\alpha$ from the Xtend spectrum, while the Fe\,{\sc i}-K$\alpha$ doublet, the  Fe\,{\sc xxv}-He$\alpha$ complex, the Fe\,{\sc xxvi}-Ly$\alpha$ doublet, and the Fe\,{\sc i}-K$\beta$ line were clearly resolved in the Resolve spectrum.
In this section, we simultaneously fit these spectra with the XAS model. 

\subsection{XAS Model}\label{subsec:XASmodel}
\begin{table*}
\caption{Limitations of the parameter space for the XAS model fitting.}
\label{tab:model}
\begin{center}
\begin{tabular}{lcccc}
\hline
Parameter & Unit & mCVs & non-mCVs & ABs \\
\hline

\multicolumn{5}{l}{\textbf{Absorption}}\\
\multicolumn{5}{l}{\textbf{\tt{phabs}}}\\
\hspace{1em}Hydrogen column density $N_{\rm H}$ &
$10^{22}$ cm$^{-2}$ &
(free)\footnotemark[$*$] &
\multicolumn{2}{c}{$6.0$ (free)\footnotemark[$\dag$]} \\
\hline

\multicolumn{5}{l}{\textbf{Thermal Plasma}}\\
\multicolumn{5}{l}{\textbf{\tt{vmshift}}}\\
\hspace{1em}Galactic rotation $v_{\text{rot}}$ &
km s$^{-1}$ &
\multicolumn{3}{c}{$-40$ (fixed)\footnotemark[$\ddag$]} \\
\hspace{1em}Doppler shift $v_{\text{XAS}}$ &
km s$^{-1}$ &
$<600$\footnotemark[$\S$] &
--- &
--- \\
\multicolumn{5}{l}{\textbf{\tt{bapec}}}\\
\hspace{1em}Electron temperature $kT_{\rm e}$ &
keV &
$10.0\,\text{--}\,20.0$ &
$5.0\,\text{--}\,10.0$ &
$0.6\,\text{--}\,3.0$ \\

\hspace{1em}Abundance $Z$ &
solar &
$0.20\,\text{--}\,0.36$\footnotemark[$\|$] &
$0.41\,\text{--}\,0.75$\footnotemark[$\|$] &
$0.1\,\text{--}\,0.4$ \\

\hspace{1em}Doppler broadening $\sigma_{\text{XAS}}$ &
km s$^{-1}$ &
$=\,v_{\text{XAS}}$ &
$100\,\text{--}\,500$\footnotemark[$\#$] &
0 (fixed) \\
\hline

\multicolumn{5}{l}{\textbf{Iron Fluorescence }}\\
\multicolumn{5}{l}{\textbf{\tt{vmshift}}}\\
\hspace{1em}Fe\,{\sc i}-K Gaussian line shift $v_{\text{Fe\,{\sc i}-K}}$ &
km s$^{-1}$ &
\multicolumn{3}{c}{(free)} \\
\multicolumn{5}{l}{\textbf{\tt{gaussian}}}\\
\hspace{1em}Fe\,{\sc i}-K$\alpha_{1}$ Center Energy &
keV &
\multicolumn{3}{c}{$6.40401$ (fixed)\footnotemark[$**$]} \\

\hspace{1em}Fe\,{\sc i}-K$\alpha_{2}$ Center Energy &
keV &
\multicolumn{3}{c}{$6.39103$ (fixed)\footnotemark[$**$]} \\

\hspace{1em}Fe\,{\sc i}-K$\beta$ Center Energy &
keV &
\multicolumn{3}{c}{$7.05818$ (fixed)\footnotemark[$**$]} \\

\hspace{1em}Fe\,{\sc i}-K$\alpha$ equivalent width EW$_{6.4}$ &
eV &
$160$ (fixed)\footnotemark[$\dag\dag$] &
$100$ (fixed)\footnotemark[$\dag\dag$] &
$43$ (fixed)\footnotemark[$\dag\dag$] \\

\hspace{1em}Fe\,{\sc i}-K Gaussian line width
$\sigma_{\text{Fe\,{\sc i}-K}}$ &
km s$^{-1}$ &
\multicolumn{3}{c}{(free)} \\
\hline
\end{tabular}
\end{center}

\vspace{2mm}

\begin{tabnote}
\footnotemark[$*$] The $N_{\rm H}$ values for mCVs were set to initial values higher than the interstellar value to account for their intrinsic self-absorption.

\footnotemark[$\dag$]  The initial value was set to $6.0\times10^{22}$ cm$^{-2}$, representing the typical interstellar absorption toward the GC.

\footnotemark[$\ddag$] The value was adopted from \citet{Sanders2022_MNRAS}.

\footnotemark[$\S$] The ranges of $v_{\text{XAS}}$ and $\sigma_{\text{XAS}}$ for mCVs were determined based on the accretion flow model of \citet{Hayashi2023_ApJ} and the XRISM results for AM Herculis and EX Hydrae reported by \citet{Terada2026_ApJ} and \citet{Ohshiro2026_ApJL}, respectively.

\footnotemark[$\|$] The abundance was allowed to vary within a $\pm30\%$ range of the values reported by \citet{Nobukawa2016_ApJ}, based on the 95\% confidence interval of the abundance distribution.

\footnotemark[$\#$] The range of $\sigma_{\text{XAS}}$ for non-mCVs is based on the XRISM result for SS Cygni \citep{Ishida2026_PASJ}.

\footnotemark[$**$]  The center energies of the neutral iron lines are taken from \citet{Deslattes2003_ROMP}.

\footnotemark[$\dag\dag$] We fixed the equivalent width of the combined Fe\,{\sc i}-K$\alpha_{1}$ and K$\alpha_2$ lines at the value reported by \citet{Nobukawa2021_PASJ}.

\end{tabnote}
\end{table*}

Following the modeling framework in \citet{Nobukawa2016_ApJ}, \citet{Nobukawa2021_PASJ}, and \citet{Koyama2024_ApJ}, we assumed three types of XAS models for the GCXE spectral analysis to reproduce the combined X-ray emission from point sources in the GC.
In the previous studies, we obtained flux-weighted mean spectra for the individual sources of AB, mCV, and non-mCV using Suzaku \citep{Nobukawa2016_ApJ, Xu2016_ApJ}.
They fitted the spectra with a model consisting of a single collisional ionization equilibrium (CIE) plasma, which is {\tt apec} in XSPEC \citep{Smith2001_ApJ}, plus some neutral emission lines using Gaussians with photo-electric absorption. 

In this study, we additionally incorporated the velocity structure into the spectral model based on previous studies and the XRISM PV observation results.
We considered the barycentric correction, the velocity shift associated with Galactic rotation, and the intrinsic Doppler shift and broadening of the thermal plasma and fluorescence iron lines of the XASs in the Resolve spectrum.
Note that we adopted separate assumptions for the velocity structures of the thermal plasma and fluorescence iron lines, as they reflect different physical processes.
Because the velocity structures are constrained by the high spectral resolution of Resolve, the velocity components were included only in the Resolve model, whereas they were fixed at 0 km\,s$^{-1}$ in the Xtend model.
The adopted model components for the three types of XASs and their parameters are described below:

\begin{align}
    {\text{mCVs}} = {\tt phabs}_{\text{mCV}}\times  {\tt vmshift}(v_{\text{barycor}}) \quad \quad \quad \quad \quad \quad \quad \quad \quad \quad \quad \quad \quad \quad \quad \quad \quad \quad \quad \nonumber\\
    \times \bigg[ {\tt vmshift}(v_{\text{Fe\,{\sc i}-K}}) \times ({\tt gauss}_{\text{Fe\,{\sc i}-K}\alpha_{1}} 
    + {\tt gauss}_{\text{Fe\,{\sc i}-K}\alpha_{2}} \quad \quad \quad \quad \quad \quad \quad \quad \quad \quad \quad \quad \quad \nonumber\\
   + {\tt gauss}_{\text{Fe\,{\sc i}-K}\beta}) + {\tt vmshift} (v_{\text{rot}}) \times {\tt vmshift} (v_{\text{XAS}}) \times {\tt bapec} \bigg] \quad \quad \quad \quad \quad \quad \quad \quad \quad \quad
    \label{eq:model_mcv} \\
    {\text{non-mCVs}} = {\tt phabs}_{\text{non-mCV}}\times {\tt vmshift}(v_{\text{barycor}})\quad \quad \quad \quad \quad \quad \quad \quad \quad \quad \quad \quad \quad \quad \quad \quad \nonumber\\
   \times \bigg[ {\tt vmshift}(v_{\text{Fe\,{\sc i}-K}}) \times ({\tt gauss}_{\text{Fe\,{\sc i}-K}\alpha_{1}} 
    + {\tt gauss}_{\text{Fe\,{\sc i}-K}\alpha_{2}} \quad \quad \quad \quad  \quad \quad \quad \quad \quad  \quad \quad \quad \quad \nonumber\\
    + {\tt gauss}_{\text{Fe\,{\sc i}-K}\beta}) + {\tt vmshift} (v_{\text{rot}}) \times {\tt bapec} \bigg] \quad \quad \quad \quad \quad \quad \quad \quad \quad \quad \quad \quad \quad \quad \quad \quad \quad 
    \label{eq:model_nmcv} \\
    {\text{ABs}} = {\tt phabs}_{\text{AB}}\times {\tt vmshift}(v_{\text{barycor}}) \quad \quad \quad \quad \quad \quad \quad \quad \quad \quad \quad  \quad \quad \quad \quad \quad \quad \quad \quad \quad \quad \nonumber\\
    \times \bigg[ {\tt vmshift}(v_{\text{Fe\,{\sc i}-K}}) \times ({\tt gauss}_{\text{Fe\,{\sc i}-K}\alpha_{1}} 
    + {\tt gauss}_{\text{Fe\,{\sc i}-K}\alpha_{2}} \quad \quad \quad \quad  \quad \quad \quad \quad \quad\quad \quad \quad \quad  \nonumber\\
    + {\tt gauss}_{\text{Fe\,{\sc i}-K}\beta}) + {\tt vmshift} (v_{\text{rot}}) \times {\tt bapec} \bigg] \quad \quad \quad \quad \quad \quad \quad \quad \quad \quad \quad \quad \quad \quad \quad \quad \quad 
    \label{eq:model_ab}
\end{align}

We use {\tt phabs} to account for photoelectric absorption, adopting the photoelectric absorption cross-sections of \citet{Verner1996_ApJ}.
Assuming that intrinsic absorption is negligible, we set a typical interstellar column density of $N_{\rm H}\,\sim\,6\,\times\,10^{22}~{\rm cm^{-2}}$ as an initial value for the ABs, which is the typical value toward the GC \citep{Ebisawa2001_Science, Yamauchi2009_PASJ}.
For non-mCVs, we also adopted only the typical interstellar absorption toward the GC, assuming negligible intrinsic absorption \citep{Wada2017_PASJ}.
In contrast, typical mCVs show intrinsic self-absorption of $N_{\rm H}\,\sim\,10^{23}~{\rm cm^{-2}}$ (e.g., \cite{Mukai2015_ApJL}).
We therefore allowed these absorption parameters as free parameters to account for both the intrinsic self-absorption and the interstellar absorption toward the GC.

The thermal plasma component was modeled with {\tt bapec}, which contains a parameter for Doppler broadening velocity $\sigma_{\text{XAS}}$, for the XAS model following \citet{Nobukawa2016_ApJ}.
For the CV components, the range of electron temperature $kT_{\rm e}$ was referenced to previous studies with Suzaku. 
The standard relative error of the CV abundances mentioned in \citet{Nobukawa2016_ApJ} is $11\,\text{--}\,12\%$. 
In the case of non-mCV samples ($N\,=\,14$), the 95\% confidence interval estimated from the abundance distribution corresponds to an uncertainty of approximately $25\%$ relative to the mean value.
We therefore adopt a more conservative allowance of $\pm\,30\%$ around the mean in this study.
\citet{Nobukawa2016_ApJ} reported a representative temperature of $kT_{\rm e}\,\sim\,3~{\rm keV}$ for the AB component.
However, because their sample is biased toward relatively bright sources, this temperature may be systematically overestimated, and the true average temperature of the AB population is likely lower \citep{Nobukawa2021_PASJ}.
We thus set the ranges of $kT_{\rm e}$ and abundance to $0.6\,\text{--}\,3.0$~keV and $0.1\,\text{--}\,0.4$~solar.

For the thermal plasma kinematics, we considered the Galactic rotation common to all XASs by applying a Doppler shift {\tt vmshift} ($v_{\text{rot}}$) to the entire model and linking the parameters.
The line-of-sight velocity was fixed at $-40$~km\,s$^{-1}$, corresponding to the observed region ($l\,=\,\timeform{-0.2D}\,\text{--}\,\timeform{-0.1D}$), based on the Galactic rotation curve derived from infrared observations by \citet{Sanders2022_MNRAS}.

In addition, we introduce the independent velocity structures associated with plasma deposition for each XAS model.
In IPs, a major constituent of the mCV population, hot plasma flows toward the white dwarf surface through accretion columns formed by the strong magnetic field. 
The resulting post-shock region contains hot thermal plasma and is considered one of the primary origins of the Fe-K line emission.
XRISM observations of AM Herculis, EX Hydrae, and other theoretical calculations indicate that Doppler shifts and Doppler broadening of several hundred km\,s$^{-1}$ arise from the post-shock region \citep{Terada2026_ApJ, Ohshiro2026_ApJL}.
Assuming a top-down view of the accretion column, we considered both the Doppler shift (redshift) and the Doppler broadening caused by the velocity gradient within the plasma.
Specifically, an additional {\tt vmshift} ($v_{\text{XAS}}$) was applied to the mCV model component and linked to the {\tt bapec} broadening velocity $\sigma_{\text{XAS}}$, with its upper limit set to $600$~km\,s$^{-1}$ \citep{Hayashi2023_ApJ}.

Non-mCV spectra are expected to include Doppler broadening from Keplerian motion of the accreting plasma in the boundary layer.
We set the {\tt bapec} broadening velocity ($\sigma_{\text{XAS}}$) in the non-mCVs model to be free, with the range of 100\,--\,500~km\,s$^{-1}$, which refers to the XRISM result from the quiescent state of SS Cygni as the representative of non-mCVs \citep{Ishida2026_PASJ}

For ABs, the contribution of intrinsic plasma motions to the observed line width is expected to be small, as Fe-line widths observed in ABs are generally consistent with thermal broadening alone (e.g., \cite{Kurihara2025_PASJ}). 
We therefore neglected any intrinsic velocity structure and fixed the Doppler broadening to $0$~km\,s$^{-1}$.

\begin{table*}
\caption{Best-fit parameters for the Resolve and Xtend joint spectral fitting with the original XAS model.}
\label{tab:joint}
\begin{center}
\begin{tabular}{lcccc}
\hline
Parameter & Unit & mCVs & non-mCVs & ABs \\
\hline

Hydrogen column density $N_{\rm H}$ &
$10^{22}$ cm$^{-2}$ &
$45\,\pm\,4$ &
\multicolumn{2}{c}{$6.0\,\pm\,0.3$} \\

Electron temperature $kT_{\rm e}$ &
keV &
$14.0_{-1.3}^{+1.5}$ &
$5.5_{-0.5}^{+0.4}$ &
$1.27_{-0.13}^{+0.08}$ \\

Abundance $Z$ &
solar &
$0.36~(>\,0.35)$ &
$0.75~(>\,0.74)$ &
$0.40~(>\,0.39)$ \\
\hline

Surface brightness\footnotemark[$*$] &
$10^{-13}$~erg\,s$^{-1}$\,cm$^{-2}$\,arcmin$^{-2}$ &
$1.13\,\pm\,0.09$ &
$1.00_{-0.11}^{+0.13}$ &
$0.52_{-0.07}^{+0.12}$ \\

\hline

{\it C}-statistic\,/\,d.o.f. &
&
\multicolumn{3}{c}{958.55\,/\,717} \\

\hline
\end{tabular}
\end{center}

\vspace{2mm}

\begin{tabnote}
\footnotemark[$*$] Estimated 2\,--\,10 keV surface brightness.
\end{tabnote}

\end{table*}

Based on the obtained spectral features, we modeled the fluorescence line of Fe\,{\sc i}-K$\alpha$ separated into Fe\,{\sc i}-K$\alpha_{1}$, Fe\,{\sc i}-K$\alpha_{2}$, and Fe\,{\sc i}-K$\beta$ using three Gaussian functions ({\tt gaussian}).
The central energies of the three lines were fixed to their theoretical values according to \citet{Deslattes2003_ROMP} (6.40401~keV, 6.39103~keV, and 7.05818~keV for Fe\,{\sc i}-K$\alpha_{1}$, Fe\,{\sc i}-K$\alpha_{2}$, and Fe\,{\sc i}-K$\beta$, respectively).
The intensity of Fe\,{\sc i}-K$\alpha_{2}$ was fixed at 0.5 times that of Fe\,{\sc i}-K$\alpha_{1}$, while that of Fe\,{\sc i}-K$\beta$ was fixed at 0.125 times that of Fe\,{\sc i}-K$\alpha$ \citep{Kaastra1993_AAS}. 
The EWs of the Fe\,{\sc i}-K$\alpha_{1}$ and K$\alpha_{2}$ lines for each XAS were fixed such that their sum matches the EW value of the Fe\,{\sc i}-K$\alpha$ line (EW$_{6.4}$) reported in \citet{Nobukawa2021_PASJ}.
Both Gaussian line widths $\sigma_{\text{Fe\,{\sc i}-K}}$ of {\tt gaussian} and {\tt vmshift} $v_{\text{Fe\,{\sc i}-K}}$ for Doppler shifts were set as free parameters.
These parameters for the three XASs are listed in table \ref{tab:model}.

\subsubsection*{CXB, NXB, and Barycentric correction}
We modeled the cosmic X-ray background (CXB) following \citet{Kushino2002_PASJ}.
The CXB component was represented by a power-law model with a photon index of $\Gamma\,=\,1.412$.
We fixed its intensity to the value reported by \citet{Kushino2002_PASJ}.
The absorbing interstellar hydrogen column density for the CXB was assumed to be twice that for the GCXE, accounting for absorption by the Galactic interstellar medium both in front of and behind the GC.

We used the Resolve\footnote{\url{https://heasarc.gsfc.nasa.gov/docs/xrism/analysis/nxb/resolve_nxb_spectral_model.html}} and Xtend\footnote{\url{https://heasarc.gsfc.nasa.gov/docs/xrism/analysis/nxb/xtend_nxb_spectral_model.html}} NXB spectral model version 1 provided by the XRISM team.
We fixed the spectral shapes and adjusted the overall normalization to match the observed count rates in the high-energy bands, where the source contribution is negligible.
Specifically, we scaled the spectra such that the count rates in the $20\,\text{--}\,29$~keV band for Resolve and the $18\,\text{--}\,24$~keV band for Xtend were matched.
The resulting NXB models correspond to $2\,\text{--}\,10$~keV count rates of $4.5\,\times\,10^{-3}$ and $5.8\,\times\,10^{-3}$~counts\,s$^{-1}$, for Resolve and Xtend, respectively.

We applied a barycentric correction to all spectral models calculated with the {\tt helcorr} routine in PyAstronomy, which accounts for the Earth's rotation \citep{Piskunov2002_AA}.
We calculated the correction using the Earth's projected velocity along the line of sight to the target at the time of observation, including Earth's rotation. 
The barycentric velocity correction was estimated to be $v_{\text{barycor}}\,=\,-27.7$~km\,s$^{-1}$.

\begin{figure*}[ht!]
\includegraphics[width=9cm,angle=0]{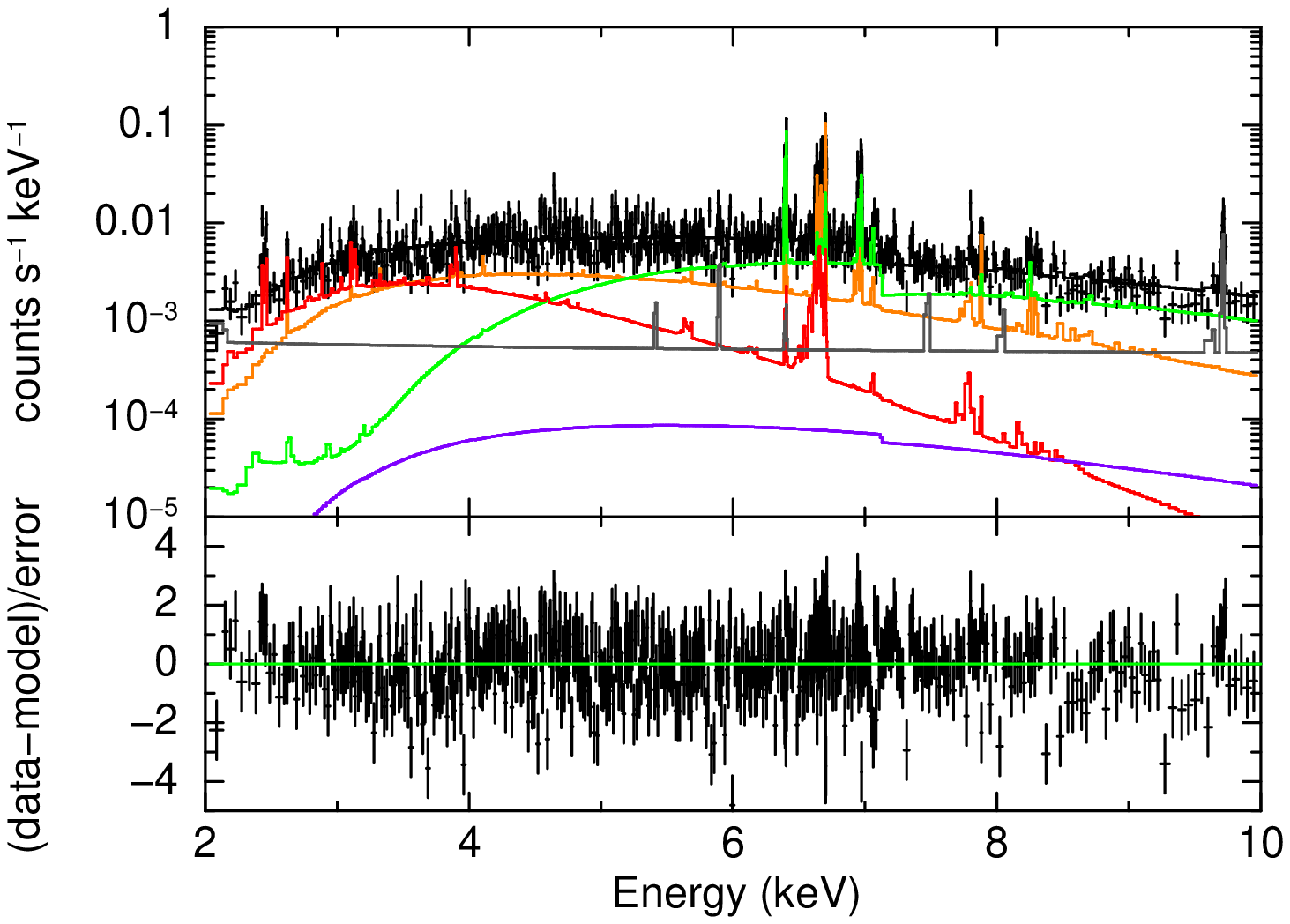}
\includegraphics[width=9cm,angle=0]{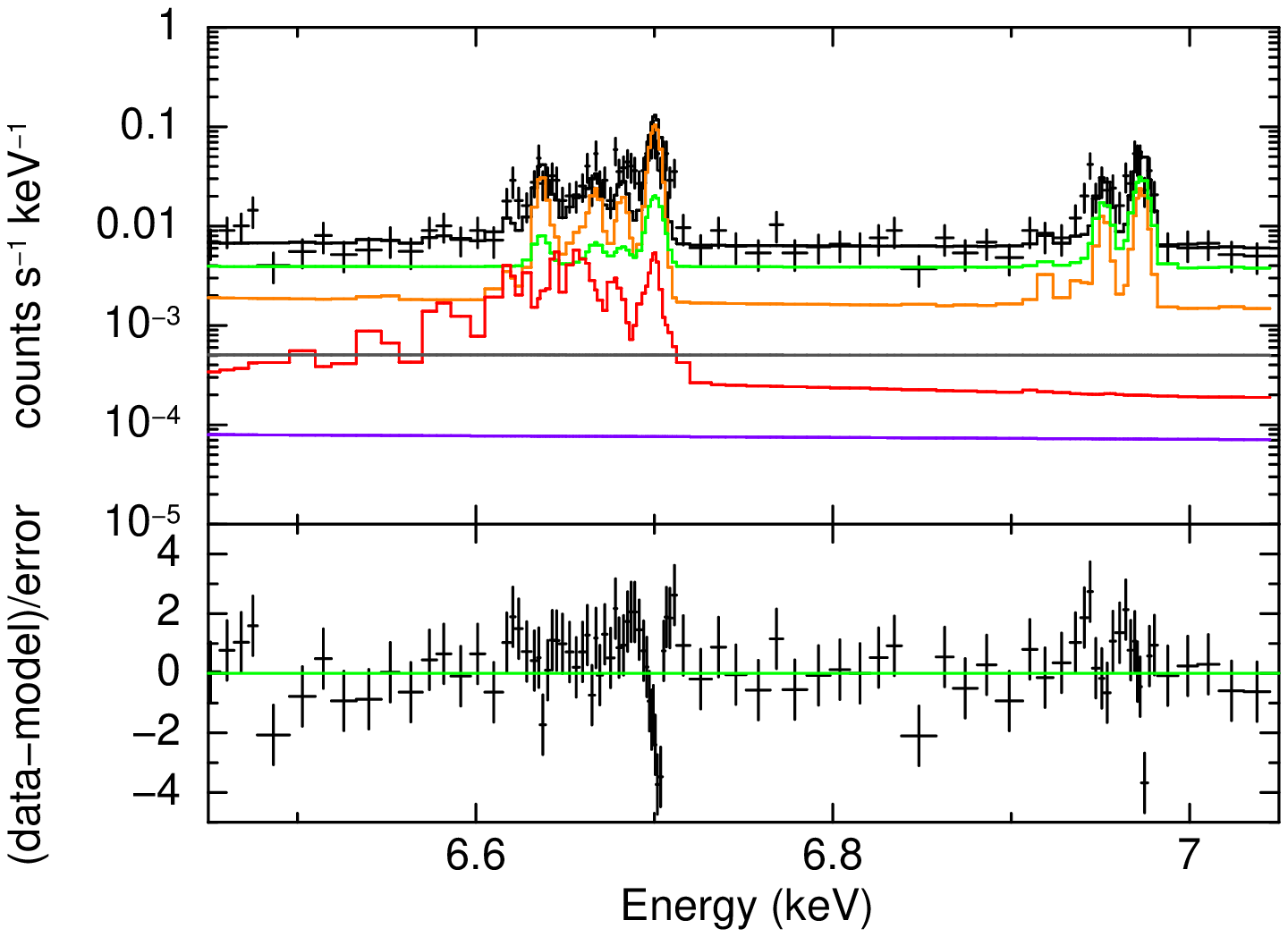}
\includegraphics[width=9cm,angle=0]{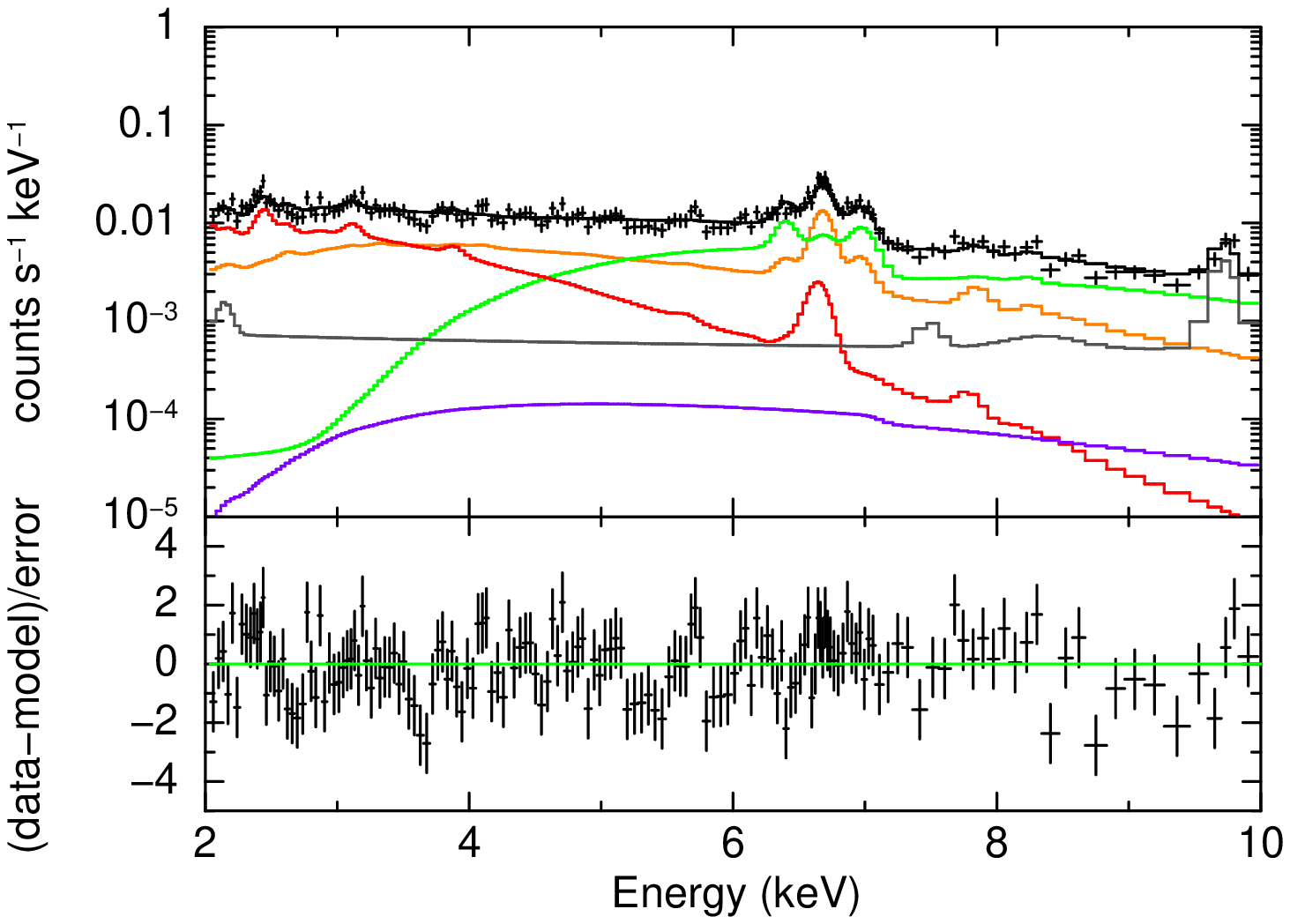}
\includegraphics[width=9cm,angle=0]{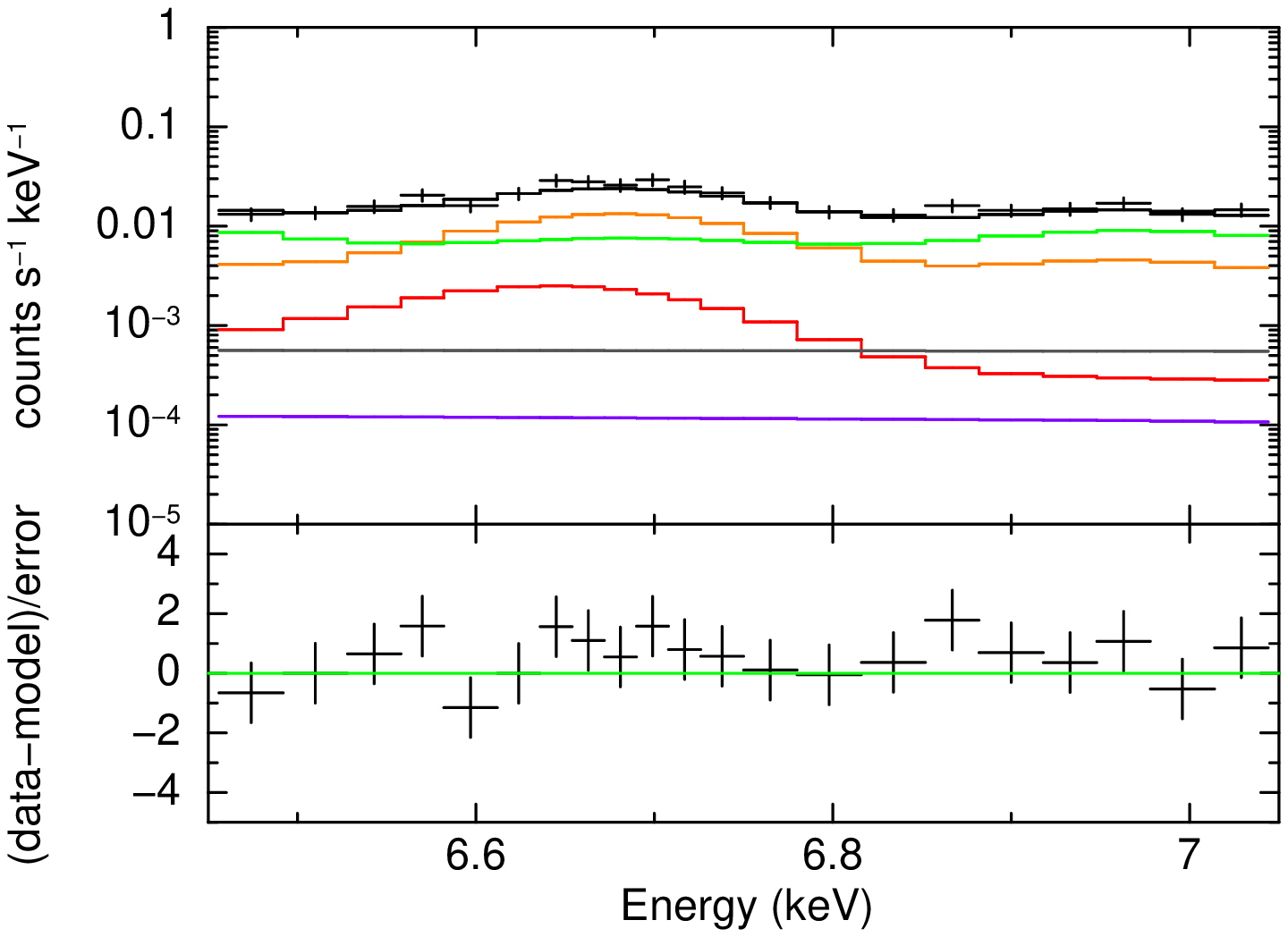}
\caption{
Joint fit of the Resolve (upper) and Xtend (lower) spectra with the conventional X-ray active star (XAS) model adopted from the Suzaku analysis. The left panel show the spectra in the 2\,--\,10 keV band together with the best-fitting model, and the right panels show close-up views of the highly ionized iron line. Residuals are plotted in the lower subpanels. The black crosses denote the data, while the green, orange, red, purple, gray, and black lines represent the mCV, non-mCV, AB, CXB, NXB, and total model components, respectively. Alt text: Four line graphs showing the best-fitting results from the baseline XAS model.
\label{fig: joint}}
\end{figure*}

\subsection{Baseline Fit with Fixed Velocities}\label{subsec:novelocity}
Based on the model assumptions for XASs and the background described in subsection \ref{subsec:XASmodel}, we first fitted the Resolve and Xtend spectra simultaneously with all velocity parameters fixed at $0$~km\,s$^{-1}$. 
We introduced a constant factor to correct the calibration uncertainty in the effective area between the two detectors, fixed at 1.0 for Resolve and allowed to vary for Xtend.
In the spectral analyses presented below, the best-fitting cross-normalization factor for Xtend relative to Resolve was $\sim\,0.935\,\pm\,0.019$.

We obtained the result shown in figure \ref{fig: joint}, while the best-fitting parameters are listed in table \ref{tab:joint}.
The Xtend spectrum was well reproduced by this model, although the Resolve spectrum, especially near the Fe\,{\sc xxv}-He$\alpha$ and Fe\,{\sc xxvi}-Ly$\alpha$ lines, remains with large residuals (upper right panel in figure \ref{fig: joint}).
These models approximated the spectra with {\it C}-statistic\,/\,d.o.f.\,=\,958.55\,/\,717, and the contributions from the Xtend and Resolve spectra were 199.01 (166 bins) and 759.54 (563 bins), respectively.
For the Resolve spectrum, the model that accounted only for thermal broadening failed to reproduce both the intensities and profiles of highly ionized iron lines, indicating that additional velocity components, such as bulk motions, are required to fully describe the GCXE.

Based on these results, in the next section we will extend the model to include a velocity structure and verify the reproducibility of the spectra.

\subsection{Revealing Velocity Structures in XASs} \label{subsec:XAS}
\begin{figure*}[ht!]
\begin{center}
\includegraphics[width=8.5cm,angle=0]{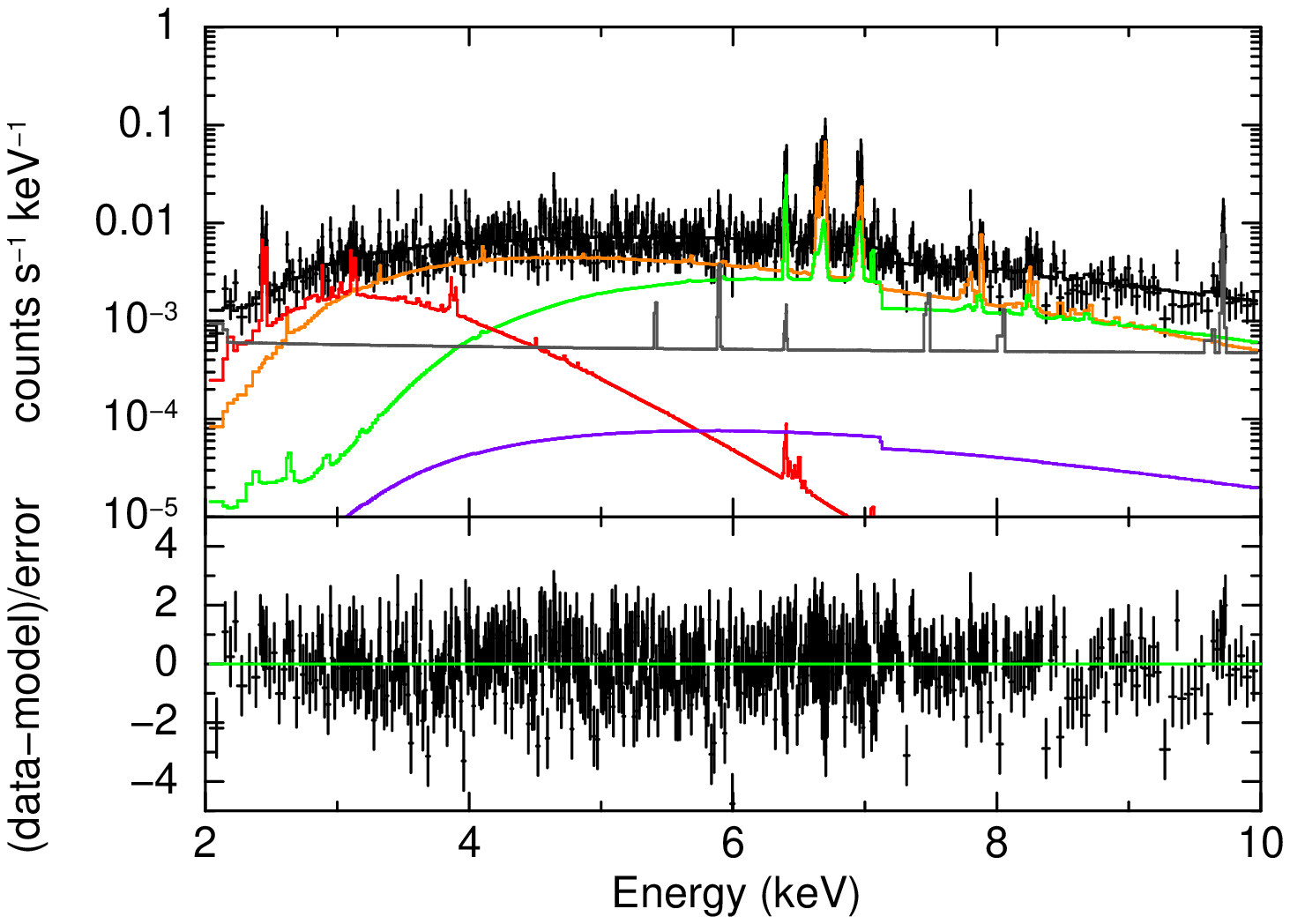}
\includegraphics[width=8.5cm,angle=0]{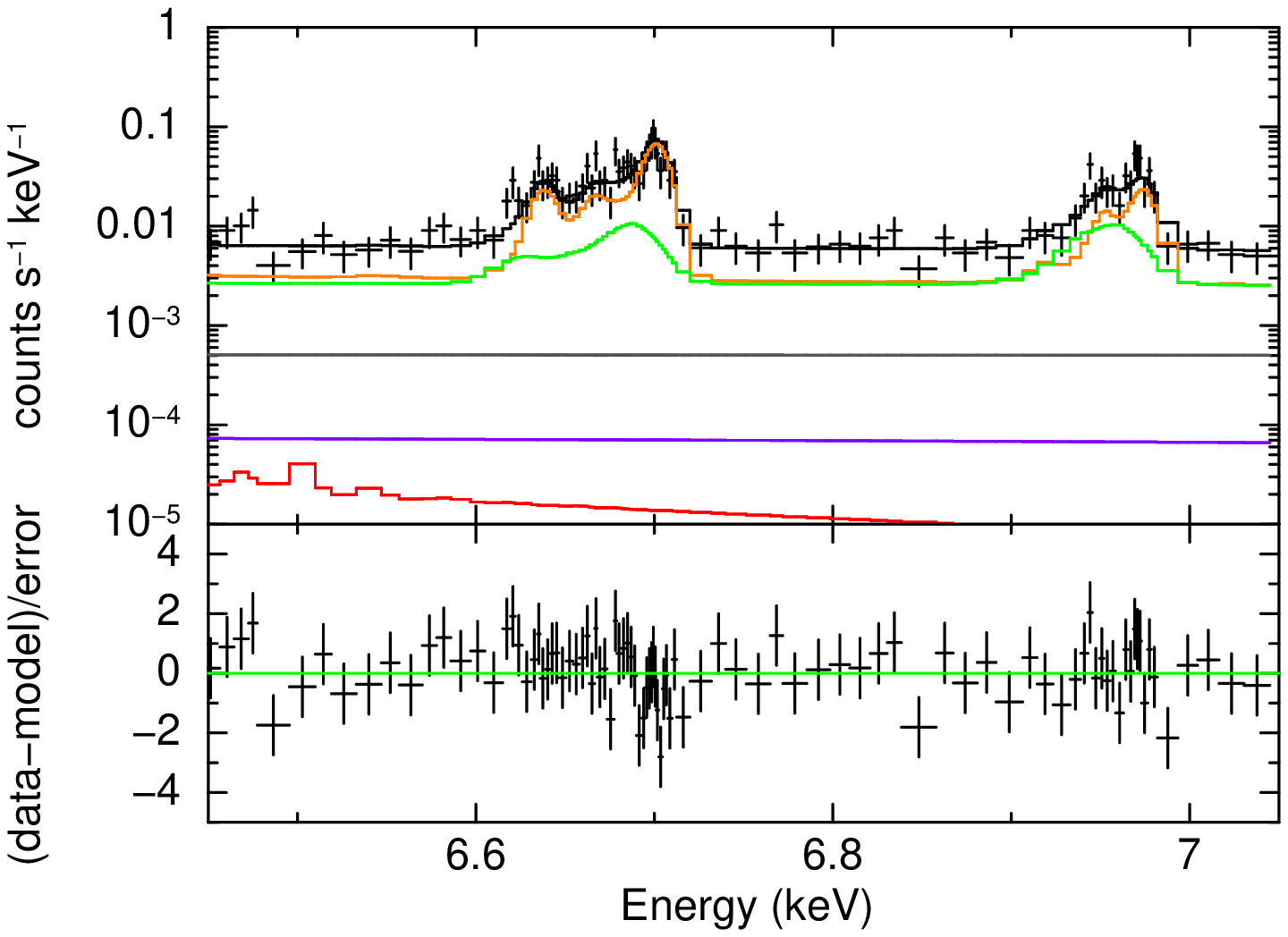}
\end{center}
\caption{Resolve spectrum (in crosses) of GCXE with the joint fitting applying the XAS model, taking into account the velocity structure (upper main panel) and fitting residuals (lower subpanel). Both show the same result in the energy band 2\,--\,10~keV (left panel) and the highly-ionized iron band (right panel). The black line shows the best-fitting. The green, orange, red, violet, and gray lines display the model components of mCVs, non-mCVs, ABs, CXB, and NXB models. Alt text: Two line graphs showing the best-fitting results from the XAS model including velocity structure.
\label{fig:XASsmod}}
\end{figure*}

The results from section \ref{subsec:novelocity} suggested that velocity structures should be incorporated into the XAS model.
We therefore applied the XAS model including velocity structures to the Resolve and Xtend spectra simultaneously, with the velocity parameters constrained to the ranges specified in section~\ref{subsec:XASmodel}.
We obtained a reasonably good fit ({\it C}-statistic\,/\,d.o.f.\,=\,771.55\,/\,713).
The best-fitting result is shown in figure \ref{fig:XASsmod}, while the best-fitting parameters are listed in table \ref{tab:XASsmod}.

\begin{table*}
\caption{Best-fitting parameters of the XAS model assuming velocity structures.}
\label{tab:XASsmod}
\begin{center}
\begin{tabular}{lcccc}
\hline
Component & Unit & mCVs & non-mCVs & ABs \\
\hline

\multicolumn{5}{l}{\textbf{Thermal Plasma}}\\
\hspace{1em}Hydrogen column density $N_{\rm H}$ &
$10^{22}$ cm$^{-2}$ &
$39_{-5}^{+6}$ &
\multicolumn{2}{c}{$8.5_{-0.8}^{+0.4}$} \\

\hspace{1em}Electron temperature $kT_{\rm e}$ &
keV &
$10~(<\,11)$ &
$6.4\,\pm\,0.4$ &
$0.6~(<\,0.7)$ \\

\hspace{1em}Abundance $Z$ &
solar &
$0.36~(>\,0.34)$ &
$0.75~(>\,0.74)$ &
$0.40~(>\,0.36)$ \\

\hspace{1em}Doppler shift $v_{\text{XAS}}$\footnotemark[$*$] &
km s$^{-1}$ &
$600~(>\,400)$ &
--- &
--- \\

\hspace{1em}Doppler broadening $\sigma_{\text{XAS}}$ &
km s$^{-1}$ &
$=\,v_{\text{XAS}}$ &
$280_{-30}^{+40}$ &
$0$ (fixed) \\
\hline

\multicolumn{5}{l}{\textbf{Iron Fluorescence}}\\
\hspace{1em}Fe\,{\sc i}-K$\alpha$ equivalent width EW$_{6.4}$ &
eV &
$160$ (fixed) &
$100$ (fixed) &
$43$ (fixed) \\

\hspace{1em}Line shift $v_{\text{Fe\,{\sc i}-K}}$\footnotemark[$*$]\footnotemark[$\dag$] &
km s$^{-1}$ &
\multicolumn{3}{c}{$10\pm40$} \\

\hspace{1em}Line width $\sigma_{\text{Fe\,{\sc i}-K}}$\footnotemark[$\dag$] &
km s$^{-1}$ &
\multicolumn{3}{c}{$160_{-30}^{+60}$} \\
\hline

Surface brightness\footnotemark[$\ddag$] &
$10^{-13}$~erg\,s$^{-1}$\,cm$^{-2}$\,arcmin$^{-2}$ &
$0.80_{-0.06}^{+0.08}$ &
$1.49_{-0.09}^{+0.08}$ &
$0.33_{-0.15}^{+0.05}$ \\
\hline

{\it C}-statistic\,/\,d.o.f. &
&
\multicolumn{3}{c}{771.55\,/\,713} \\
\hline
\end{tabular}
\end{center}

\vspace{2mm}

\begin{tabnote}
\footnotemark[$*$] Velocities are given in the Local Standard of Rest (LSR) frame.

\footnotemark[$\dag$] Common to the three XAS components.

\footnotemark[$\ddag$] Surface brightness in the 2\,--\,10 keV band.
\end{tabnote}

\end{table*}

By introducing velocity structures into the original XAS model (see section \ref{subsec:novelocity}), the model reproduced the overall spectral shape and the profiles of the major iron emission lines, yielding a satisfactory fit even to the high-resolution Resolve spectrum.
The total absorbed surface brightness of the XASs within the FoV was estimated to be $2.62_{-0.18}^{+0.12}\,\times\,10^{-13}$~erg\,s$^{-1}$\,cm$^{-2}$\,arcmin$^{-2}$ in 2\,--\,10~keV.

This analysis revealed the velocity structures of the three XAS components contributing to the GCXE for the first time.
Hereafter, the velocity shifts are corrected to the Local Standard of Rest (LSR) frame by subtracting 10~km\,s$^{-1}$, following the calculation based on \citet{Ando2011_PASJ}. 
The corrected Doppler shifts are denoted by $v_{\text{XAS}}$, whereas the broadening velocities are quoted without this correction.
Clear differences in the inherent accretion velocities were observed between the CV subclasses: $v_{\text{XAS}}\,=\,\sigma_{\text{XAS}}\,=600\,(>\,400)$~km\,s$^{-1}$ for mCVs and $\sigma_{\text{XAS}}\,=\,280_{-30}^{+40}$~km\,s$^{-1}$ for non-mCVs.
For the fluorescence iron lines in this region, we obtained a line shift of $v_{\text{Fe\,{\sc i}-K}}\,=\,10\,\pm\,40$~km\,s$^{-1}$ and a line width of $\sigma_{\text{Fe\,{\sc i}-K}}\,=\,160_{-30}^{+60}$~km\,s$^{-1}$.

While the updated model successfully reproduced the majority of the GCXE spectrum, detailed inspection of the residuals in figure \ref{fig:XASsmod} reveals remaining issues in the highly ionized iron emission line.
Specifically, the models overestimated the resonance line of Fe\,{\sc xxv}-He$\alpha$ complex, while it underestimated the intercombination and forbidden lines.
Furthermore, inconsistencies in the intensity of the Fe\,{\sc xxvi}-Ly$\alpha$ line were observed.
If we forcus only the high-energy iron lines (6.55\,--\,7.05~keV), {\it C}-statistic\,/\,d.o.f. was $96.65\,/\,88$.
Therefore, although the XAS model incorporating velocity structures reproduces the overall characteristics of the GCXE spectrum, it fails to fully reproduce the detailed intensity ratios and fine structures of the highly ionized iron emission lines.
This result suggests the contribution from additional radiation sources, such as the diffuse plasma component.

\subsection{Simultaneous Fit with the XAS and Additional Diffuse Plasma Models} \label{subsec:diffuse}
The XAS model accounted for the velocity structures, but systematic residuals remained around the Fe\,{\sc xxv}-He$\alpha$ complex.
In particular, narrow line features that the XAS model failed to reproduce are evident around these lines.
Motivated by this result, we considered introducing a CM component and an additional diffuse plasma component based on \citet{Nobukawa2021_PASJ} and \citet{Koyama2024_ApJ}.

Although this region is not directly affected by the bright XRNe, the CM is widely distributed across the GC.
We thus incorporated a model consisting of a $\Gamma\,=\,2.13$ power-law with strong photo-electric absorption plus three Gaussian functions for Fe\,{\sc i}-K$\alpha$ and Fe\,{\sc i}-K$\beta$ lines \citep{Uchiyama2013_PASJ}.
The line shift $v_{\text{Fe\,{\sc i}-K}}$ and Doppler broadening $\sigma_{\text{Fe\,{\sc i}-K}}$ were tied to those of the corresponding emission lines in the XAS components.
We fixed the absorption column density at a reasonable value representing the combined effects of interstellar absorption toward the GC and absorption within the molecular cloud.
The EW of the Fe\,{\sc i}-K$\alpha$ line, EW$_{6.4}$, was fixed to 1~keV following \citet{Nobukawa2021_PASJ}.

Applying the XAS model with the CM component to the spectra, we obtained a fit with  {\it C}-statistic\,/\,d.o.f.\,=\,771.55\,/\,712 in the 2\,--\,10~keV band.
Compared with the XAS model fit, adding the CM component alone did not improve the fit. 
The contribution of the CM component was sufficiently small, with an absorbed surface brightness within the FoV in the 2\,--\,10~keV band of $<\,7\,\times\,10^{-16}$~erg\,s$^{-1}$\,cm$^{-2}$\,arcmin$^{-2}$.

In \citet{Nobukawa2021_PASJ} and \citet{Koyama2024_ApJ}, two additional diffuse plasma components were introduced to model the low-temperature plasma ($\sim\,1~{\rm keV}$).
In contrast, we approximated the additional diffuse emission with a single plasma component because of the limited statistics compared with previous studies and the possibility that the low-temperature plasma component is intrinsically weak in the GC3 region.
More observational data would be required to independently constrain the two plasma components.

We first adopted the CIE plasma model with interstellar absorption at the GC (same as ABs and non-mCVs).
We used {\tt bapec} in XSPEC.
The abundance was allowed to vary freely, with an upper limit of two solar.
We set the Doppler shift ($v_{\text{pl}}$) as a free parameter, while the broadening velocity ($\sigma_{\text{pl}}$) was fixed at zero, which only considered the thermal Doppler broadening.

\begin{figure*}[ht!]
\begin{center}
\includegraphics[width=6cm,angle=270]{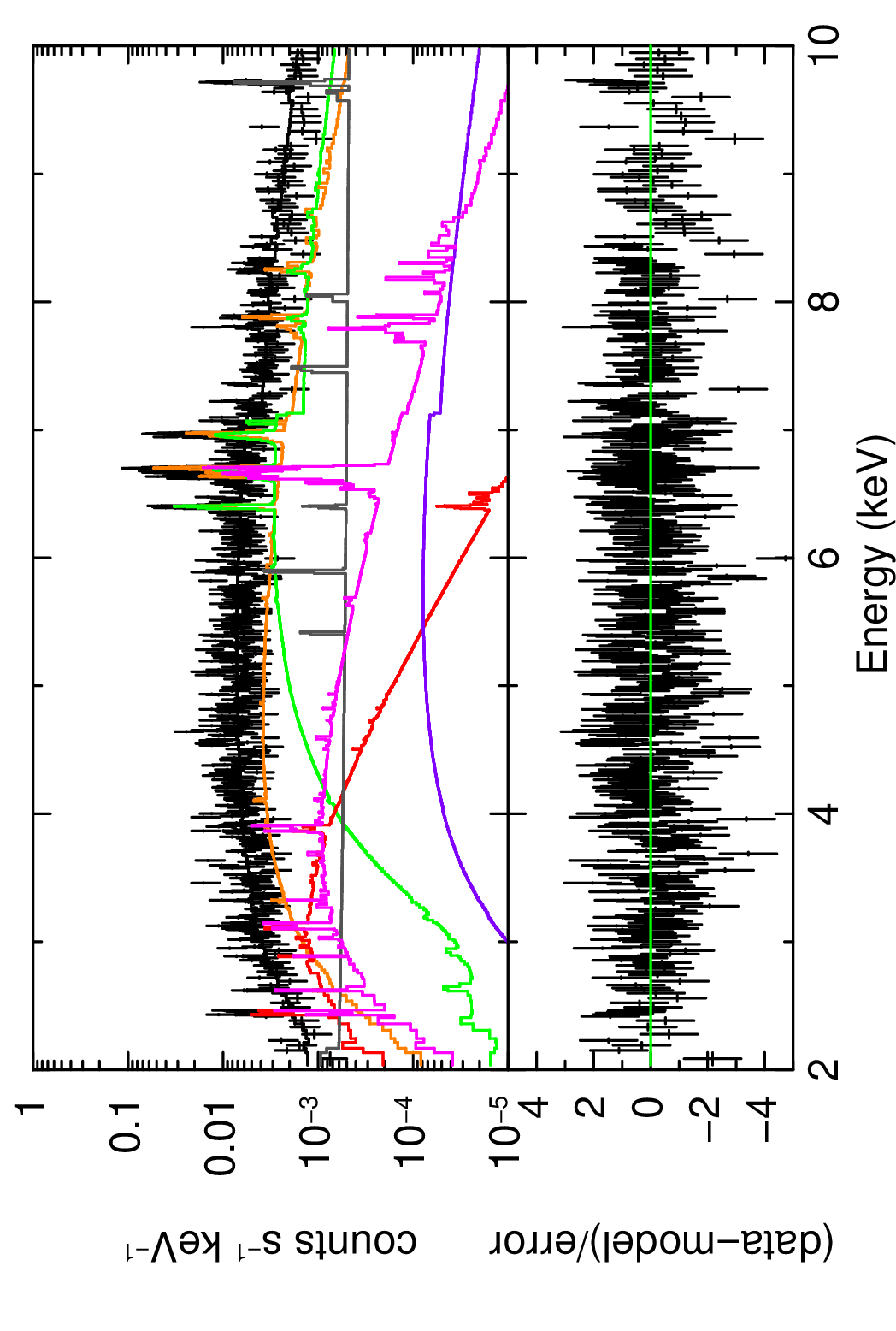}
\includegraphics[width=6cm,angle=270]{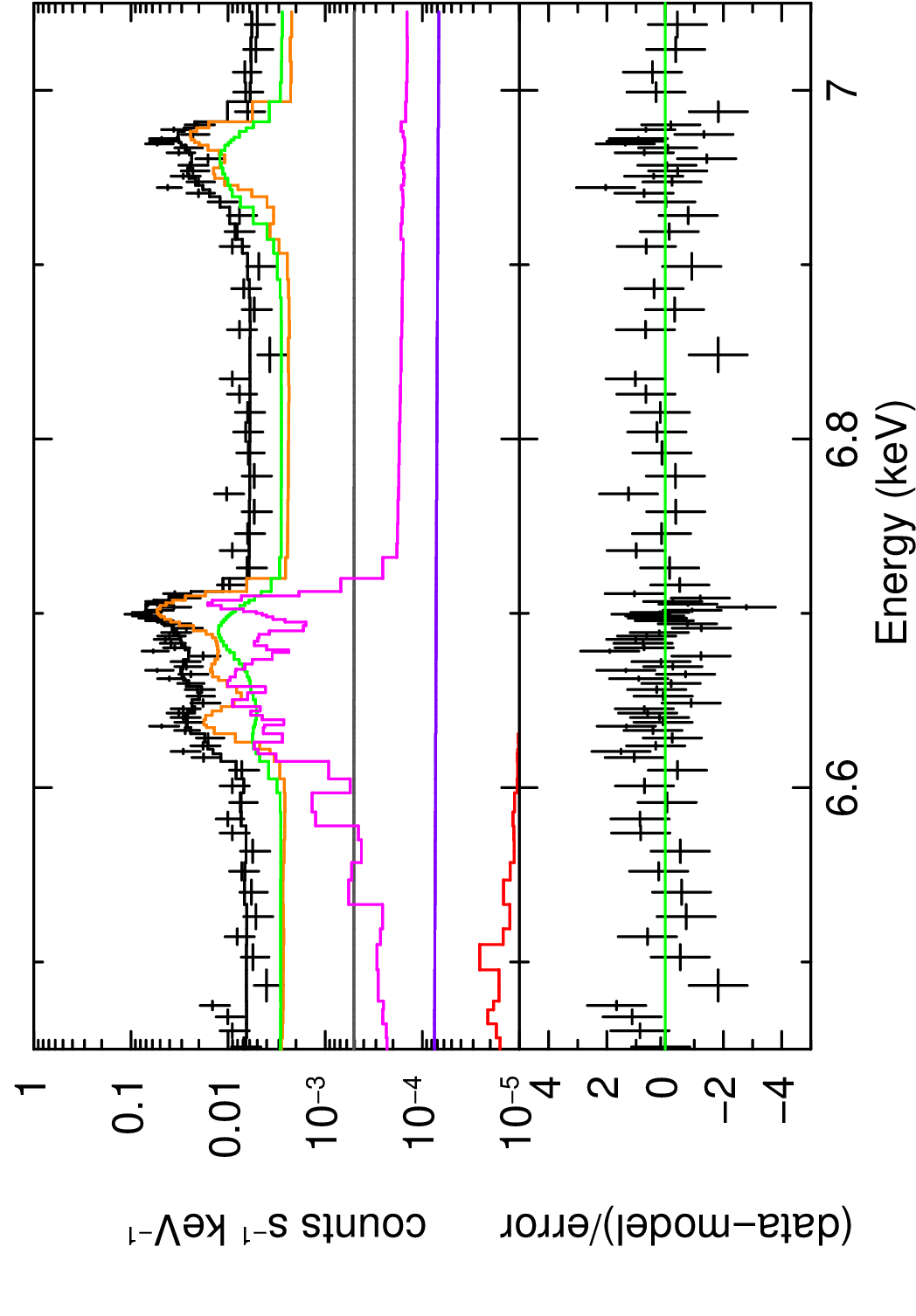}
\end{center}
\caption{Results of the joint fitting with XAS plus cold matter (CM) and collisional ionization equilibrium (CIE) plasma models. Both figures show the Resolve spectrum in the energy ranges of 2\,--\,10~keV (left) and 6.45\,--\,7.05~keV (right), respectively. The notations are the same as in figure \ref{fig:XASsmod}, and the magenta line indicates the component of the CIE plasma model. Alt text: Two line graphs showing the joint-fitting results using XAS, cold matter, and collisional ionization equilibrium plasma models.
\label{fig: CIEsmod}}
\end{figure*}

\begin{table*}
\caption{Best-fitting parameters with the XAS plus additional diffuse plasma models (CIE plasma).}
\label{tab:CIEmod}
\begin{center}
\setlength{\tabcolsep}{2pt}
\begin{tabular}{lcccccc}
\hline
Component & Unit & mCVs & non-mCVs & ABs & CIE plasma & CM \\
\hline
\multicolumn{7}{l}{\textbf{Thermal plasma}} \\

\hspace{1em}Hydrogen column density $N_{\rm H}$
& $10^{22}$ cm$^{-2}$
& $41\,\pm\,5$
& \multicolumn{3}{c}{$7.7_{-0.4}^{+0.5}$}
& $21$ (fixed)\footnotemark[$*$] \\

\hspace{1em}Electron temperature $kT_{\rm e}$
& keV
& $10~(<\,11)$
& $7.3_{-0.5}^{+0.6}$
& $0.60~(<\,0.62)$
& $1.56_{-0.14}^{+0.19}$
& --- \\

\hspace{1em}Abundance $Z$
& solar
& $0.36~(>\,0.35)$
& $0.75~(>\,0.73)$
& $0.40~(>\,0.33)$
& $2.0~(>\,1.6)$
& --- \\

\hspace{1em}Doppler shift 
$v_{\text{XAS}}$ or $v_{\text{pl}}$\footnotemark[$\dag$]
& km s$^{-1}$
& $500~(>\,400)$
& ---
& ---
& $-250_{-70}^{+60}$
& --- \\

\hspace{1em}Doppler broadening 
$\sigma_{\text{XAS}}$ or $\sigma_{\text{pl}}$
& km s$^{-1}$
& $=\,v_{\text{XAS}}$
& $250\,\pm\,40$
& 0 (fixed)
& 0 (fixed)
& --- \\

\hline
\multicolumn{7}{l}{\textbf{Iron Fluorescence}} \\

\hspace{1em}Photon index $\Gamma$
&
&
---
& ---
& ---
& ---
& 2.13 (fixed) \\

\hspace{1em}Fe\,{\sc i}-K$\alpha$ equivalent width EW$_{6.4}$
& eV
& 160 (fixed)
& 100 (fixed)
& 43 (fixed)
& ---
& 1000 (fixed) \\

\hspace{1em}Line shift 
$v_{\text{Fe\,{\sc i}-K}}$\footnotemark[$\dag$]\footnotemark[$\ddag$]
& km s$^{-1}$
& \multicolumn{3}{c}{$10\,\pm\,40$}
& ---
& =\,XASs \\

\hspace{1em}Line width 
$\sigma_{\text{Fe\,{\sc i}-K}}$\footnotemark[$\ddag$]
& km s$^{-1}$
& \multicolumn{3}{c}{$160_{-30}^{+60}$}
& ---
& =\,XASs \\

\hline
Surface brightness\footnotemark[$\S$]
& $10^{-13}$~erg\,s$^{-1}$\,cm$^{-2}$\,arcmin$^{-2}$
& $0.86\,\pm\,0.06$
& $1.29_{-0.11}^{+0.12}$
& $0.24_{-0.03}^{+0.06}$
& $0.24_{-0.06}^{+0.07}$
& $<\,0.007$ \\

\hline
{\it C}-statistic\,/\,d.o.f.
&
& \multicolumn{5}{c}{754.08\,/\,708} \\

\hline
\end{tabular}
\end{center}

\vspace{2mm}

\begin{minipage}{0.95\textwidth}
\begin{tabnote}
\footnotemark[$*$] Absorption column density adopted from \citet{Uchiyama2013_PASJ}. 

\footnotemark[$\dag$] Velocities are given in the Local Standard of Rest (LSR) frame.

\footnotemark[$\ddag$] Common to the three XAS and CM components.

\footnotemark[$\S$] Surface brightness in the 2\,--\,10 keV band.

\end{tabnote}

\end{minipage}

\end{table*}

An application of the additional CIE plasma model approximated the spectra with {\it C}-statistic\,/\,d.o.f.\,=\,754.08\,/\,708.
The best-fitting result of the Resolve spectrum is shown in figure \ref{fig: CIEsmod}, while the best-fitting parameters are listed in table \ref{tab:CIEmod}.
Restricting the evaluation to the highly ionized iron line (6.55\,--\,7.05~keV), we obtained a {\it C}-statistic\,/\,d.o.f. of 82.40\,/\,83.
The fit was improved by $\Delta C = 14.25$ for a five degrees of freedom reduction, compared to applying the XAS model alone. 
The physical parameters of the additional CIE plasma component were estimated to an electron temperature of $kT_{\rm e}\,=\,1.56_{-0.14}^{+0.19}$~keV, an abundance of $Z\,>\,1.6$~solar, and a Doppler shift velocity of $v_{\rm{pl}}\,=\,-250_{-70}^{+60}$~km\,s$^{-1}$.
The total absorbed surface brightness of XASs within the FoV in 2--10~keV was $2.39_{-0.13}^{+0.15}\,\times\,10^{-13}$~erg\,s$^{-1}$\,cm$^{-2}$\,arcmin$^{-2}$, while that of the additional CIE plasma was $0.24_{-0.06}^{+0.07}\,\times\,10^{-13}$~erg\,s$^{-1}$\,cm$^{-2}$\,arcmin$^{-2}$.

Although the addition of the CIE plasma component improved the fit, the Fe\,{\sc xxv}-He$\alpha$ complex was still not satisfactorily reproduced.
The best-fitting CIE component was blueshifted by several hundred km\,s$^{-1}$, preventing it from reproducing the observed resonance line. Consequently, the excess at the resonance line remaining from the XAS model persisted (sub-panel in figure~\ref{fig: CIEsmod}).
This result suggests that a CIE plasma component is insufficient to account for the residuals remaining from the fitting with the XAS model alone.

We therefore replaced the CIE plasma with a recombining plasma (RP) model for the additional diffuse component, following the Suzaku analyses of the GCXE \citep{Nobukawa2021_PASJ, Koyama2024_ApJ}.
The non-equilibrium ionization plasma model {\tt brnei} \citep{Chakraborty2023_ApJ} was adopted for the RP component. 
The assumptions regarding the abundances and velocity structures were the same as those used for the CIE plasma model.

\begin{figure*}[ht!]
\begin{center}
\includegraphics[width=6cm,angle=270]{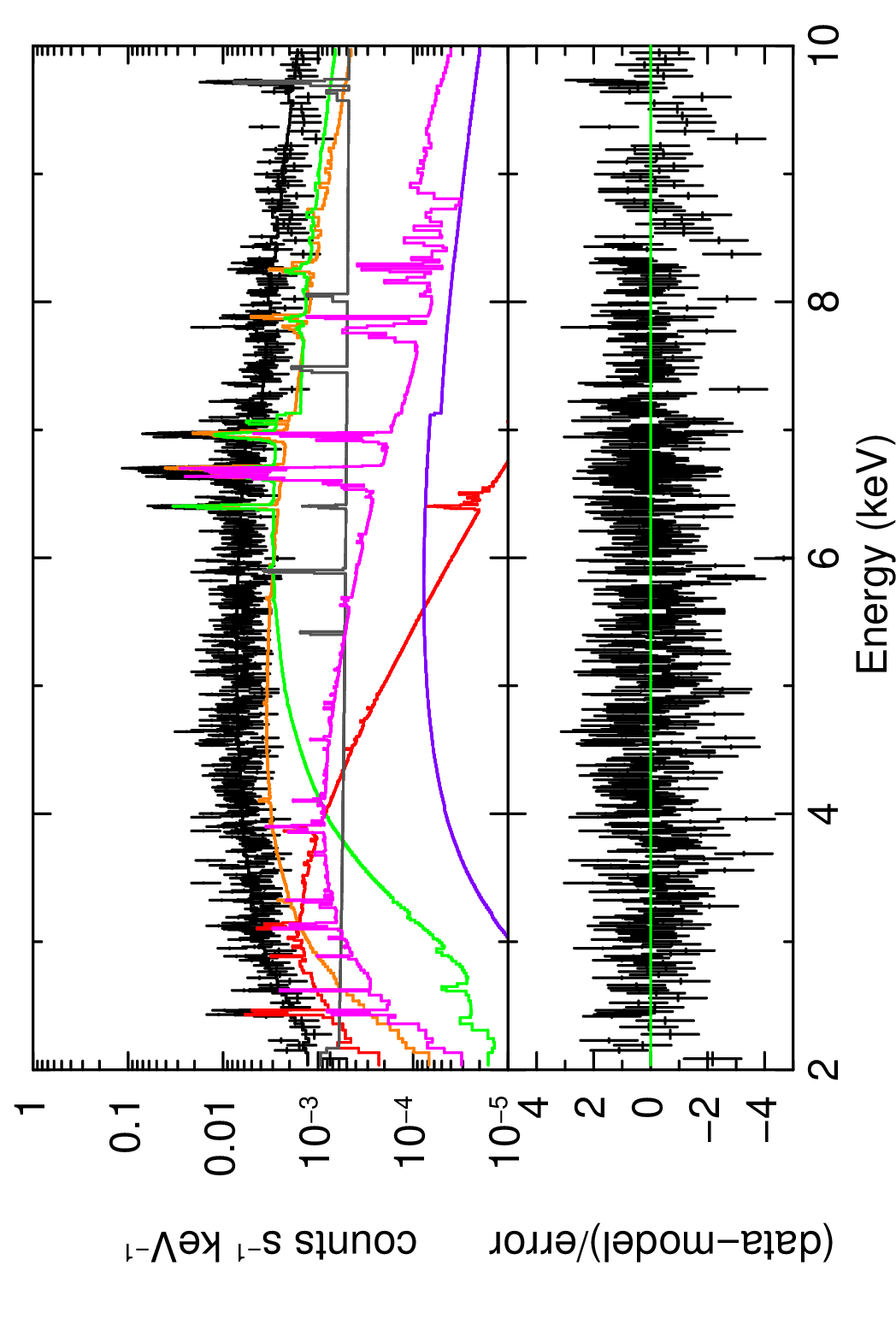}
\includegraphics[width=6cm,angle=270]{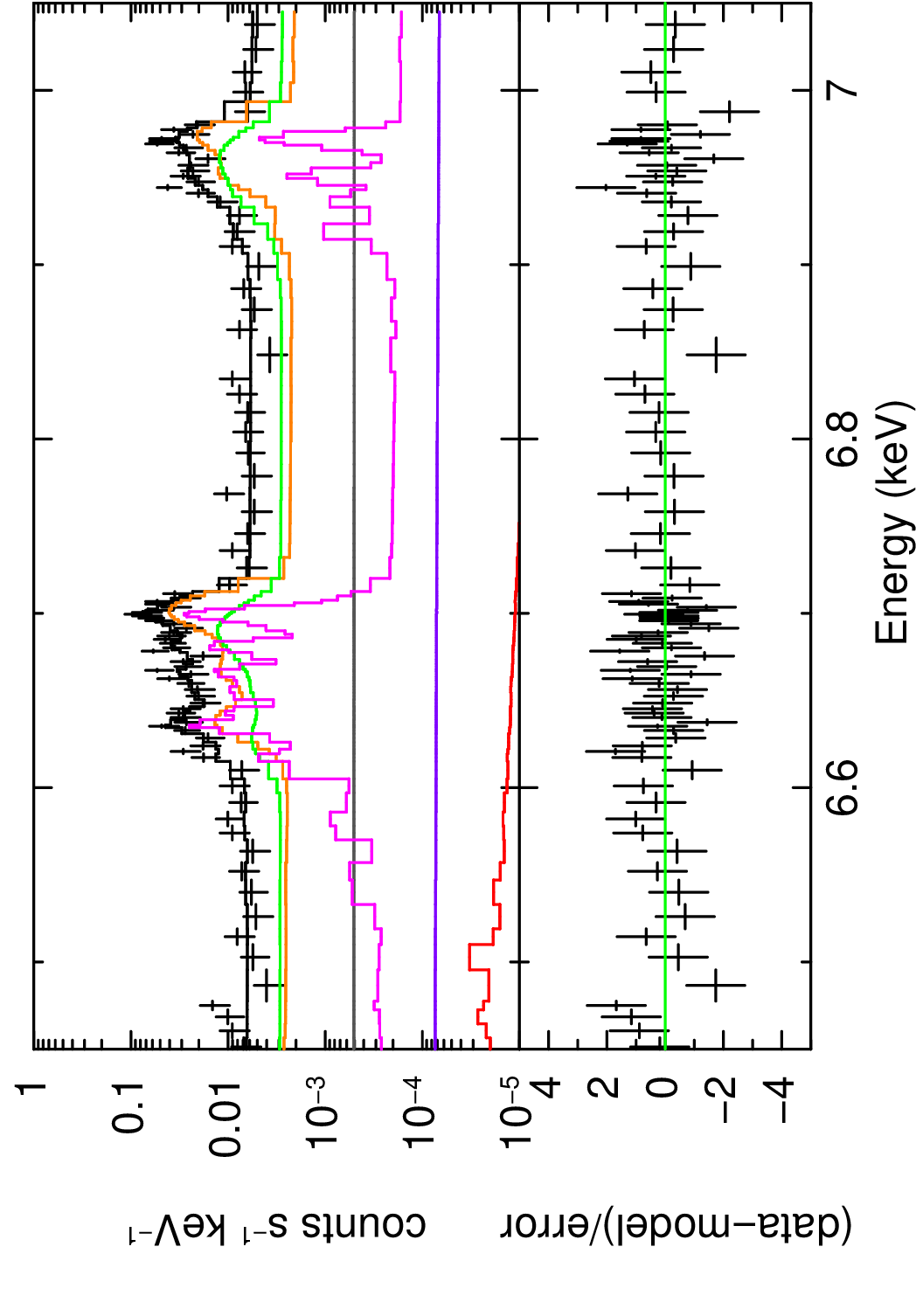}
\end{center}
\caption{Results of the joint fitting with XAS plus cold matter (CM) and recombining plasma (RP) models. Both show the best-fit models to the Resolve spectrum. The energy ranges of the left and right panels are 2\,--\,10~keV and 6.45\,--\,7.05~keV, respectively. The notations are the same as in figures \ref{fig:XASsmod}, and the magenta line shows the component of the RP model. Alt text: Two line graphs showing the joint-fitting results using XAS, cold matter, and recombining plasma models.
\label{fig: RPmod}}
\end{figure*}

\begin{table*}
\caption{Best-fitting parameters with the XAS plus additional diffuse plasma models (RP).}
\label{tab:RPmod}

\begin{center}
\setlength{\tabcolsep}{3pt}
\begin{tabular}{lcccccc}
\hline
Component & Unit & mCVs & non-mCVs & ABs & RP & CM \\
\hline
\multicolumn{7}{l}{\textbf{Thermal plasma}} \\

\hspace{1em}Hydrogen column density $N_{\rm H}$
& $10^{22}$ cm$^{-2}$
& $36\,\pm\,4$
& \multicolumn{3}{c}{$8.1_{-0.6}^{+0.4}$}
& $21$ (fixed)\footnotemark[$*$] \\

\hspace{1em}Electron temperature $kT_{\rm e}$
& keV
& $10~(<\,11)$
& $7.7_{-0.4}^{+0.7}$
& $0.60~(<\,0.62)$
& $1.7_{-0.2}^{+0.4}$
& --- \\

\hspace{1em}Ionizing temperature $kT_{\rm init}$
& keV
& ---
& ---
& ---
& $70~(>\,5)$
& --- \\

\hspace{1em}Abundance $Z$
& solar
& $0.36~(>\,0.34)$
& $0.75~(>\,0.71)$
& $0.40~(>\,0.34)$
& $2.0~(>\,1.5)$
& --- \\

\hspace{1em}Recombination timescale $\tau$
& $10^{11}$ s cm$^{-3}$
& ---
& ---
& ---
& $9_{-5}^{+2}$
& --- \\

\hspace{1em}Doppler shift 
$v_{\text{XAS}}$ or $v_{\text{pl}}$\footnotemark[$\dag$]
& km s$^{-1}$
& $500~(>\,400)$
& ---
& ---
& $30\,\pm\,40$
& --- \\

\hspace{1em}Doppler broadening 
$\sigma_{\text{XAS}}$ or $\sigma_{\text{pl}}$
& km s$^{-1}$
& $=\,v_{\text{XAS}}$
& $300_{-40}^{+60}$
& 0 (fixed)
& 0 (fixed)
& --- \\

\hline
\multicolumn{7}{l}{\textbf{Iron Fluorescence}} \\

\hspace{1em}Photon index $\Gamma$
&
&
---
& ---
& ---
& ---
& 2.13 (fixed) \\

\hspace{1em}Fe\,{\sc i}-K$\alpha$ equivalent width EW$_{6.4}$
& eV
& 160 (fixed)
& 100 (fixed)
& 43 (fixed)
& ---
& 1000 (fixed) \\

\hspace{1em}Line shift 
$v_{\text{Fe\,{\sc i}-K}}$\footnotemark[$\dag$]\footnotemark[$\ddag$]
& km s$^{-1}$
& \multicolumn{3}{c}{$10\,\pm\,40$}
& ---
& =\,XASs \\

\hspace{1em}Line width 
$\sigma_{\text{Fe\,{\sc i}-K}}$\footnotemark[$\ddag$]
& km s$^{-1}$
& \multicolumn{3}{c}{$160_{-30}^{+60}$}
& ---
& =\,XASs \\

\hline
Surface brightness\footnotemark[$\S$]
& $10^{-13}$~erg\,s$^{-1}$\,cm$^{-2}$\,arcmin$^{-2}$
& $0.90_{-0.07}^{+0.06}$
& $1.18_{-0.11}^{+0.14}$
& $0.28\,\pm\,0.05$
& $0.26_{-0.04}^{+0.09}$
& $<\,0.008$ \\

\hline
{\it C}-statistic\,/\,d.o.f.
&
& \multicolumn{5}{c}{748.09\,/\,706} \\

\hline
\end{tabular}

\end{center}

\vspace{2mm}

\begin{minipage}{0.95\textwidth}
\begin{tabnote}
\footnotemark[$*$] Absorption column density adopted from \citet{Uchiyama2013_PASJ}. 

\footnotemark[$\dag$] Velocities are given in the Local Standard of Rest (LSR) frame.

\footnotemark[$\ddag$] Common to the three XAS and CM components.

\footnotemark[$\S$] Surface brightness in the 2\,--\,10 keV band.

\end{tabnote}
\end{minipage}

\end{table*}

When we applied the additional diffuse plasma model assuming the RP to the Resolve and Xtend spectra simultaneously, we obtained a good fit ({\it C}-statistic\,/\,d.o.f.\,=\,748.09\,/\,706).
The result of the Resolve was described in figure \ref{fig: RPmod}, while the best-fitting parameters were listed in table \ref{tab:RPmod}.
The {\it C}-statistic improved by 23.46 for a reduction of seven degrees of freedom compared with the XAS-only model.
Replacing the additional CIE plasma component with the RP model further improved the fit, reducing the {\it C}-statistic by 5.99 at the cost of two additional free parameters. 
Restricting the highly ionized iron-line band (6.55\,--\,7.05~keV), the XAS$\,+\,$RP model achieved a {\it C}-statistic\,/\,d.o.f. of 76.68\,/\,81, with an improvement of 19.97 in {\it C}-statistic compared with the XAS model alone.
This indicates that the improved fit in the highly ionized iron-line band primarily drives the overall improvement.
In particular, the RP model successfully reproduced the narrow structures of the Fe\,{\sc xxv}-He$\alpha$ complex that remain unresolved by the CIE plasma model.

The physical parameters of the additional RP component were obtained to an electron temperature of $kT_{\rm e}\,=\,1.7_{-0.2}^{+0.4}$~keV, an ionizing temperature of $kT_{\rm init}\,>\,5$~keV, an abundance of $Z\,>\,1.5$~solar, an recombination timescale of $\tau\,=\,9^{+2}_{-5}\,\times\,10^{11}$~s\,cm$^{-3}$, and a Doppler shift velocity of $v_{\rm{pl}}\,=\,30\,\pm\,40$~km\,s$^{-1}$.
In addition, when the Doppler broadening of the RP component $\sigma_{\rm{pl}}$ was treated as a free parameter, an upper limit of $<\,140$~km\,s$^{-1}$ was obtained.

The total absorbed surface brightness of XASs within the FoV in 2\,--\,10~keV was $2.36_{-0.14}^{+0.16}\,\times\,10^{-13}$~erg\,s$^{-1}$\,cm$^{-2}$\,arcmin$^{-2}$, while that of the RP was $0.26_{-0.04}^{+0.09}\,\times\,10^{-13}$~erg\,s$^{-1}$\,cm$^{-2}$\,arcmin$^{-2}$.

For the CM component, no significant detection was obtained regardless of whether the additional diffuse plasma was modeled as a CIE plasma or RP component.
The resulting upper limit on the absorption-corrected 2\,--\,10~keV CM surface brightness in the FoV was constrained to $<\,(7\,\text{--}\,8)\times10^{-16}$~erg\,s$^{-1}$\,cm$^{-2}$\,arcmin$^{-2}$, approximately two orders of magnitude lower than the total surface brightness of the XAS components.

\section{Discussion} \label{sec:discussion}
In this study, we extended the previous GCXE decomposition based on emission-line intensities by incorporating velocity-structure information into the XAS model, thereby achieving a more quantitative spectral decomposition. 
Consistent with \citet{Nobukawa2016_ApJ, Nobukawa2021_PASJ, Koyama2024_ApJ}, the original XAS model underestimated the EWs of the highly ionized iron emission lines. 
Introducing the velocity structures significantly improved the overall spectral agreement, with the Doppler shift and broadening.
Nevertheless, a narrow residual structure remained around the Fe\,{\sc xxv}-He$\alpha$ complex, indicating that the XAS components alone are still insufficient to reproduce the GCXE spectra.

The XAS model adopted in this study is a first-order approximation in which each source population is represented by a single-temperature {\tt apec} model. 
In reality, XASs, particularly CVs, are known to exhibit multi-temperature plasma components, as demonstrated in the XRISM spectra of AM Herculis, EX Hydrae, and the quiescence phase of SS Cygni \citep{Terada2026_ApJ, Ohshiro2026_ApJL, Ishida2026_PASJ}. 
However, the multi-temperature plasma model does not change the velocity broadening nor shift of the emission lines, and hence does not explain the narrow line structure.

Our study demonstrates that the narrow line structure is represented by the additional diffuse plasma component, in particular in the recombining state (RP).
In the following, we discuss the physical properties of the XAS and additional diffuse plasma components in the GCXE based on the best-fitting XAS$\,+\,$RP model.

\subsection{Contribution of XASs to the GCXE} \label{subsec:contribution}
The observed surface brightness of the total XAS components in 2\,--\,10~keV is approximately nine times higher than that of the additional diffuse plasma, demonstrating that the XASs dominate the GCXE emission. 
Among the XASs, mCVs, non-mCVs, and ABs contribute approximately $\sim\,$34\%, $\sim\,$45\%, and $\sim\,$11\%, respectively, to the total surface brightness, indicating that non-mCVs are the most dominant contributors to the GCXE.
When only the highly ionized iron-line band (6.55\,--\,7.05~keV) is considered, the contributions of mCVs and non-mCVs are estimated to be approximately $\sim\,$37\% and $\sim\,$48\%, respectively, while the contribution from ABs is negligible ($\lesssim$\,1\%). 
Thus, CVs account for about 85\% of the emission in this band, suggesting that CVs, particularly non-mCVs, contribute significantly to highly ionized iron emission lines.

\citet{Xu2016_ApJ} reported that both IPs and DNe make significant contributions to the Fe\,{\sc xxv}-He$\alpha$ and Fe\,{\sc xxvi}-Ly$\alpha$ emission lines based on the Fe\,{\sc xxvi}-Ly$\alpha$\,/\,Fe\,{\sc xxv}-He$\alpha$ line ratio. 
They further argued that a contribution from DNe is required to reproduce the EWs of the GCXE.
Moreover, \citet{Nobukawa2021_PASJ} and \citet{Koyama2024_ApJ} concluded that non-mCVs are the dominant contributors to the GCXE by applying the XAS model to the Suzaku spectra. 
In particular, compared with the Suzaku results obtained with the XAS\,+\,diffuse plasma model, the present study shows a similar trend despite the different assumptions adopted for the non-mCV component (see section~\ref{subsec:XAS} and \ref{subsec:diffuse}).

To test for the presence of an additional diffuse plasma, we incorporated a CM component into the spectral model. 
However, this component was not statistically significant, yielding only an upper limit of $8\,\times\,10^{-16}$~erg\,s$^{-1}$\,cm$^{-2}$\,arcmin$^{-2}$ for its absorbed surface brightness.
Note that this constraint depends on the assumed model for the Fe\,{\sc i}-K$\alpha$ emission from CVs.
When the Fe\,{\sc i}-K$\alpha$ EW and line width are assumed to be those measured with XRISM for CVs (EW$_{6.4}\,=\,60\,\text{--}\,70$~eV and $\sigma_{\text{Fe\,{\sc i}-K}}\,=\,400\,\text{--}\,500$~km\,s$^{-1}$) following \citet{Terada2026_ApJ} and \citet{Ishida2026_PASJ}, the allowed CM surface brightness changes substantially, and the CM component can account for more than 50\% of the observed Fe\,{\sc i}-K$\alpha$ emission.

\subsection{Physical properties of the additional diffuse plasma} \label{subsec:properties}
The best-fitting XAS\,+\,RP model yields an emission measure (EM) of $7.3\,\times\,10^{56}~{\rm cm^{-3}}$ for the RP component within the Resolve FoV.
We assume that the additional diffuse plasma extends beyond the Resolve FoV, and that the XRISM observation samples only part of the entire plasma emission uniformly distributed over a region with a diameter of $\sim \,100$~pc.
Under this assumption, the electron density of the Resolve FoV is estimated to be $n_{\rm e}\,=\,0.076\,f^{-1/2}~{\rm cm^{-3}}$, where $f$ is a filling factor.
From the best-fitting of $\tau\,=\,n_{\rm e}t\,\sim\,9\,\times\,10^{11}$~s\,cm$^{-3}$, recombination timescale is obtained as $t\,\sim\,3.6\,\times\,10^{5}\,f^{1/2}~{\rm yr}$.
For the assumed $\sim\,100$~pc-scale plasma, the X-ray emitting mass and thermal energy are estimated to be $1.1\,\times\,10^{3}\,f^{1/2}\,M_{\odot}$ and $9.1\,\times\,10^{51}\,f^{1/2}$~erg, respectively, using the electron temperature of $kT_{\rm e}\,\sim\,1.7$~keV.

The derived thermal energy provides an important constraint on the energy source responsible for the additional diffuse plasma.
For a filling factor of $f\,=\,1.0$, the thermal energy of the diffuse plasma exceeds the typical thermal energies of Galactic X-ray SNRs ($\sim\,10^{49\,\text{--}\,50}$~erg; \cite{Tsunemi2004_proc, Ponti2015_MNRAS}) by approximately two to three orders of magnitude, making it difficult to explain the plasma as the product of a single supernova. 
In contrast, a thermal energy of $>\,10^{51}$~erg can be provided by the combined effects of multiple supernovae (SNe) and stellar winds. 
As a rough comparison, this corresponds to the energy released by approximately 100\,--\,1000 SNe, consistent with the estimate of \citet{Yamauchi1990_ApJ}.

\subsection{Origin of the recombining plasma} \label{subsec:origin}
Shock-heated low-density plasma ($\sim\,1$~cm$^{-3}$) is generally expected to be in the ionizing phase because the electron-heating timescale ($\sim\,100$~yr) is much shorter than the collisional ionization timescale ($\sim\,10^{4}$~yr) \citep{Masai1984_ApSS, Yamaguchi2020_AN}.
Therefore, the formation of an RP requires an unusual physical process, either rapid cooling of the electron temperature or an enhancement of the ionization only.

Two main mechanisms have been proposed to produce RP in SNRs: thermal conduction through interactions with ambient cold molecular clouds and adiabatic expansion (e.g., \cite{Kawasaki2002_ApJ, Sawada2012_PASJ, Uchida2012_PASJ}). 
For thermal conduction to operate efficiently, dense molecular clouds must be present in the vicinity of the plasma. 
Numerous giant molecular clouds have been identified in the GC (e.g., \cite{Tsuboi1999_ApJS}), providing potential sites where thermal conduction between the hot plasma and cold molecular gas could produce the RP.
Here, assuming a distance of 50~pc between the plasma and the molecular cloud, the thermal conduction timescale is estimated to be $3.5\,f^{-1/2}\,\times10^{4}$~yr, following \citet{Himono2023_PASJ}. 
For a filling factor of $f\,=\,1.0$, this timescale is approximately one order of magnitude shorter than the recombination timescale, indicating that the electrons can cool more rapidly than the ions recombine. 
Thermal conduction therefore remains a plausible mechanism for RP formation in the GC. 
However, confirming this scenario will require observational evidence for interactions between the hot plasma and adjacent cold gas, as well as measurements of the spatial distribution of the RP component.

We next consider the adiabatic expansion scenario. 
The electron and ionizing temperatures were estimated to be $kT_{\rm e}\,=\,1.7$~keV and $kT_{\rm init}\,>\,5$~keV, respectively. 
Under adiabatic expansion, the plasma volume must increase by at least a factor of five according to $TV^{\gamma-1}\,=\,{\rm (constant)}$, where $T$, $V$, and $\gamma$ denote the plasma temperature, volume, and adiabatic index of $\gamma\,=\,5/3$, respectively.
The Doppler broadening of the RP component was constrained to $\sigma_{\text{pl}}\,<\,140$~km\,s$^{-1}$.
Assuming that the observed Doppler broadening primarily reflects the expansion velocity, the plasma can expand to a maximum size of approximately $52\,f^{1/2}$~pc over the estimated recombination timescale. 
For a filling factor of $f\,=\,1.0$, this size is consistent with the assumed extent of the plasma, suggesting that rapid adiabatic expansion is a viable explanation for the formation of the diffuse plasma.
If this interpretation is correct, similar RP components may also be present in other regions of the GC.
Previous Suzaku studies analyzed the spectrum integrated over the entire GC and obtained similar results, supporting the interpretation presented in \citet{Nobukawa2021_PASJ} and \citet{Koyama2024_ApJ}. 
However, they did not investigate the spatial structure of the emission.
At present, therefore, observational evidence for such a widespread RP component remains limited. 

Alternatively, photoionization driven by past activities of Sgr A$^{\star}$ may provide another mechanism for producing the RP.
This scenario involves overionization of the plasma by irradiation from a strong X-ray source.
The photoionization indicator, $\xi$ parameter, is given by $\xi\,=\,L_{X}/n_{\rm e}R^{2}$,  where $R$ is the distance between this region and Sgr A$^{\star}$ \citep{Tarter1969_ApJ, Kallman2004_ApJS}.
The spectral fitting indicates an initial ionization temperature of $kT_{\rm init}\,>\,5$ keV for the RP, suggesting that a substantial fraction of iron was initially in the H-like (Fe\,{\sc xxvi}) ionization state.
To produce such a highly ionized state through photoionization, a high ionization parameter is required. 
Photoionization calculations indicate that the ion fractions of Fe\,{\sc xxv} and Fe\,{\sc xxvi} become comparable at $\log{\xi}\,\sim\,3.5$ \citep{Kallman2001_ApJS, Kallman2004_ApJS}.
We therefore adopt $\log{\xi}\,=\,3.5$ as a representative value for estimating a conservative X-ray luminosity required for photoionization.
Adopting the projected distance between Sgr A$^{\star}$ and the GC3 pointing center as the distance between Sgr A$^{\star}$ and the plasma ($R\,=\,\timeform{9.6'}$), the required X-ray luminosity is estimated to be $L_{X}\,\sim\,1.1\,f^{-1/2}\,\times\,10^{42}$~erg\,s$^{-1}$.
Although this luminosity is below the Eddington luminosity of Sgr A$^{\star}$ ($\sim\,5\,\times\,10^{44}$~erg\,s$^{-1}$), it is several orders of magnitude higher than the flare with a luminosity of $\sim\,1\,\times\,10^{39}$~erg\,s$^{-1}$ inferred to have occurred several hundred years ago \citep{Ryu2009_PASJ, Nobukawa2011_ApJL, Ryu2013_PASJ}.
In terms of luminosity, it lies between that of this event and that of the large-scale outburst with $\sim\,10^{44}$~erg\,s$^{-1}$ inferred to have occurred approximately $10^{5}$ years ago \citep{Nakashima2013_ApJ}.
Furthermore, a flare with a luminosity of $\sim\,10^{42}$~erg\,s$^{-1}$ approximately $10^{4}$ years ago has been proposed as a possible origin of the RP in Sgr A East \citep{Ono2019_PASJ}.
The X-ray luminosity required in this study is of the same order as that inferred for the Sgr A East flare, whereas the recombination timescale derived for the GC3 plasma is approximately $10^{5}$~yr.
If the RP was produced by photoionization from past activity of Sgr A$^{\star}$, it may trace past high-luminosity activity of Sgr A$^{\star}$ from an earlier epoch than those previously discussed for the GC.
In addition, \citet{Koyama2024_ApJ} indicated evidence for RP plasma throughout the GC. 
Given the widespread distribution of RP plasma, its formation is more naturally interpreted as being driven by photoionization rather than by localized processes such as adiabatic expansion or thermal conduction.

\section{Conclusion} \label{sec:conclusion}
We performed a quantitative decomposition of the GCXE spectrum observed $\timeform{9.6'}$ west of Sgr A$^{\star}$ into the XAS components, including mCVs, non-mCVs, and ABs.

While the XAS model established from previous Suzaku observations successfully reproduced the Xtend spectrum, systematic residuals remained around the Fe\,{\sc xxv}-He$\alpha$ complex and the Fe\,{\sc xxvi}-Ly$\alpha$ doublet in the Resolve spectrum. 
By incorporating Doppler shifts and line broadening into the XAS model, the overall fit was significantly improved, with Doppler shift and broadening velocities of $>\,400$~km\,s$^{-1}$ for mCVs and Doppler broadening of $\sim\,300$~km\,s$^{-1}$ for non-mCVs demonstrating that the velocity structures of XASs are essential for reproducing the high-resolution GCXE spectrum. 
This is the first study to constrain the velocity structures of the XASs in the GCXE.
Nevertheless, narrow residuals remained around the Fe\,{\sc xxv}-He$\alpha$ complex, indicating the presence of an additional narrow-line plasma component that cannot be explained by the XASs alone.

We therefore introduced an additional diffuse plasma component modeled as either a CIE plasma or RP.
The RP model best represented the narrow residuals and provided a statistically significant improvement over the XAS model alone. 
The additional plasma is characterized by a low electron temperature ($\sim\,1.7$~keV), a high ionizing temperature ($>\,5$~keV), and a small Doppler broadening ($<\,140$~km\,s$^{-1}$), suggesting the presence of a narrow-line recombining plasma in the GCXE.

The 2\,--\,10~keV surface brightness contributions of mCVs, non-mCVs, and ABs were estimated to be approximately $\sim\,$34\%, $\sim\,$45\%, and $\sim\,$11\%, respectively, indicating that non-mCVs are the most dominant contributors to the GCXE.
This trend is consistent with previous studies with Suzaku.

Assuming that the RP uniformly fills a region with a diameter of $\sim\,100$~pc, the thermal energy of $\sim\,10^{52}$~erg suggests that the plasma requires large-scale energy injection of 100\,--\,1000 SNe. 
We discuss thermal conduction, adiabatic expansion, and photoionization as possible origins of the RP.
If the RP originated from photoionization by past activities of Sgr A$^{\star}$, this interpretation would be most consistent with the possibility of widespread RP throughout the GC suggested by Suzaku observations of the integrated GC spectrum.
It may trace a luminous outburst from an earlier epoch than those inferred to date.

Future XRISM observations of CVs will further refine the velocity assumptions adopted for the XAS model, while wider mapping observations of the GC are expected to reveal the spatial distribution and origin of the additional RP identified in this study.







\begin{ack}
We thank Drs. Takayuki Hayashi, Manabu Ishida, and Yukikatsu Terada for their helpful advice on constructing CV models, which was important for this study. 
We also thank all members of the XRISM team for their support.
\end{ack}

\section*{Funding}
This work was supported by JST SPRING, Grant Number JPMJSP2115 (AY)
and JPMJSP2182 (YA). 
This work was also supported by JSPS KAKENHI Grant Numbers 
24K00677, 21K03615(MN), 
23H00151(KKN), 
and 23K22548(YM). 








\begin{thebibliography}{}

\bibitem[Anders \& Grevesse(1989)]{Anders1989_Abundances}
Anders, E., \& Grevesse, N.\ 1989, Geochim. Cosmochim. Acta, 53, 197

\bibitem[Ando et al.(2011)]{Ando2011_PASJ}
Ando, K., Nagayama, T., Omodaka, T., et al.\ 2011, \pasj, 63, 1, 45

\bibitem[Arnaud(1996)]{Arnaud1996_XSPEC}
Arnaud, K.~A.\ 1996, in Astronomical Data Analysis Software and Systems V, ed. G.~H. Jacoby \& J. Barnes, ASP Conf. Ser., 101, 17

\bibitem[Cash(1979)]{Cash1979_ApJ}
Cash, W.\ 1979, \apj, 228, 939

\bibitem[Chakraborty et al.(2023)]{Chakraborty2023_ApJ}
Chakraborty, P., Foster, A., Smith, R., et al.\ 2023, \apj, 959, 2

\bibitem[Deslattes et al.(2003)]{Deslattes2003_ROMP}
Deslattes, R. D., Kessler, E. G., Indelicato, P., de Billy, L., Lindroth, E., \& Anton, J.\ 2003, Rev. Mod. Phys., 75, 35

\bibitem[Ebisawa et al.(2001)]{Ebisawa2001_Science}
Ebisawa, K., Maeda, Y., Kaneda, H., \& Yamauchi, S.\ 2001, Science, 293, 1633

\bibitem[Hayashi et al.(2023)]{Hayashi2023_ApJ}
Hayashi, T., Mori, H., Mukai, K., Terada, Y., \& Ishida, M.\ 2023, \apj, 953, 30

\bibitem[Himono et al.(2023)]{Himono2023_PASJ}
Himono, R., Nobukawa, M., Yamauchi, S., Nobukawa, K.~K., \& Suzuki, N.\ 2023, \pasj, 75, 373


\bibitem[Ishida et al.(2026)]{Ishida2026_PASJ}
Ishida, M., Terada, Y., Ichikawa, T., et al.\ 2026, \pasj, 78, 4

\bibitem[Ishisaki et al.(2025)]{Ishisaki2025_JATIS}
Ishisaki, Y., Kelley, R.~L., Awaki, H., et al.\ 2025, J. Astron. Telesc., Instrum. Syst., 11, 042023

\bibitem[Kaastra \& Mewe(1993)]{Kaastra1993_AAS}
Kaastra, J. S., \& Mewe, R.\ 1993, \aaps, 97, 443

\bibitem[Kallman \& Bautista(2001)]{Kallman2001_ApJS}
Kallman, T., \& Bautista, M.\ 2001, \apjs, 133, 221

\bibitem[Kallman et al.(2004)]{Kallman2004_ApJS}
Kallman, T.~R., Palmeri, P., Bautista, M.~A., Mendoza, C., \& Krolik, J.~H.\ 2004, \apjs, 155, 675

\bibitem[Kawasaki et al.(2002)]{Kawasaki2002_ApJ}
Kawasaki, M.~T., Ozaki, M., Nagase, F., Masai, K., Ishida, M., \& Petre, R.\ 2002, \apj, 572, 897

\bibitem[Kelly et al.(2025)]{Kelly2025_JATIS}
Kelley, R.~L., Ishisaki, Y., Costantini, E., et al.\ 2025, J. Astron. Telesc., Instrum. Syst., 11, 042026

\bibitem[Koyama et al.(1989)]{Koyama1989_Nature}
Koyama, K., Awaki, H., Kunieda, H., Takano, S., Tawara, Y., Yamauchi, S., Hatsukade, I., \& Nagase, F.\ 1989, \nat, 339, 603

\bibitem[Koyama et al.(1996)]{Koyama1996_PASJ}
Koyama, K., Maeda, Y., Sonobe, T., Takeshima, T., Tanaka, Y., \& Yamauchi, S.\ 1996, \pasj, 48, 249

\bibitem[Koyama et al.(2007)]{Koyama2007_PASJ}
Koyama, K., Hyodo, Y., Inui, T., et al.\ 2007, \pasj, 59, S245

\bibitem[Koyama \& Nobukawa(2024)]{Koyama2024_ApJ}
Koyama, K., \& Nobukawa, M.\ 2024, \apj, 961, 205

\bibitem[Kurihara et al.(2025)]{Kurihara2025_PASJ}
Kurihara, M., Tsujimoto, M., Audard, M., et al.\ 2025, \pasj, 77, S50

\bibitem[Kushino et al.(2002)]{Kushino2002_PASJ}
Kushino, A., Ishisaki, Y., Morita, U., Yamasaki, N.~Y., Ishida, M., Ohashi, T., \& Ueda, Y.\ 2002, \pasj, 54, 327

\bibitem[Maeda et al.(2025)]{Maeda2025_JATIS}
Maeda, Y., Fujimoto, R., Awaki, H., et al.\ 2025, J. Astron. Telesc. Instrum. Syst., 11, 042014

\bibitem[Masai(1984)]{Masai1984_ApSS}
Masai, K.\ 1984, \apss, 98, 367

\bibitem[Midooka et al.(2021)]{Midooka2021_JATIS}
Midooka, T., Tsujimoto, M., Kitamoto, S., Nakaniwa, N., Maeda, Y., Ishida, M., Ebisawa, K., \& Tominaga, M.\ 2021, J. Astron. Telesc. Instrum. Syst., 7, 028005




\bibitem[Mukai et al. (2015)]{Mukai2015_ApJL}
Mukai, K., Rana, V., Bernardini, F., \& de Martino, D.,\ 2015, \apjl, 807 L30



\bibitem[Nakashima et al.(2013)]{Nakashima2013_ApJ}
Nakashima, S., Nobukawa, M., Uchida, H., Tanaka, T., Tsuru, T.~G., Koyama, K., Murakami, H., \& Uchiyama, H.\ 2013, \apj, 773, 20

\bibitem[Nobukawa et al.(2011)]{Nobukawa2011_ApJL}
Nobukawa, M., Ryu, S.~G., Tsuru, T.~G., \& Koyama, K.\ 2011, \apjl, 739, L52

\bibitem[Nobukawa et al.(2016)]{Nobukawa2016_ApJ}
Nobukawa, M., Uchiyama, H., Nobukawa, K.~K., Yamauchi, S., \& Koyama, K.\ 2016, \apj, 833, 268

\bibitem[Nobukawa \& Koyama(2021)]{Nobukawa2021_PASJ}
Nobukawa, M., \& Koyama, K.\ 2021, \pasj, 73, 1289

\bibitem[Noda et al.(2025)]{Noda2025_PASJ}
Noda, H., Mori, K., Tomida, H., et al.\ 2025, \pasj, 77, S10

\bibitem[Ohshiro et al.(2026)]{Ohshiro2026_ApJL}
Ohshiro, Y., Terada, Y., Ichikawa, T., et al.\ 2026, \apjl, 1006, L19

\bibitem[Ono et al.(2019)]{Ono2019_PASJ}
Ono, A., Uchiyama, H., Yamauchi, S., Nobukawa, M., Nobukawa, K.~K., \& Koyama, K.\ 2019, \pasj, 71, 52

\bibitem[Piskunov \& Valenti(2002)]{Piskunov2002_AA}
Piskunov, N.~E., \& Valenti, J.~A.\ 2002, \aap, 385, 1095


\bibitem[Ponti et al.(2015)]{Ponti2015_MNRAS}
Ponti, G., Morris, M. R., Terrier, R., et al.\ 2015, \mnras, 453, 172

\bibitem[Porter et al.(2025)]{Porter2025_JATIS}
Porter, F.~S., Kilbourne, C.~A., Chiao, M.~P., et al.\ 2025, J. Astron. Telesc. Instrum. Syst., 11, 042016

\bibitem[Revnivtsev et al.(2007)]{Revnivtsev2007_AA}
Revnivtsev, M., Vikhlinin, A., \& Sazonov, S.\ 2007, \aap, 473, 857

\bibitem[Revnivtsev et al.(2009)]{Revnivtsev2009_Nature}
Revnivtsev, M., Sazonov, S., Churazov, E., Forman, W., Vikhlinin, A., \& Sunyaev, R.\ 2009, \nat, 458, 1142

\bibitem[Ryu et al.(2009)]{Ryu2009_PASJ}
Ryu, S.~G., Koyama, K., Nobukawa, M., Fukuoka, R., \& Tsuru, T.~G.\ 2009, \pasj, 61, 751

\bibitem[Ryu et al.(2013)]{Ryu2013_PASJ}
Ryu, S.~G., Nobukawa, M., Nakashima, S., Tsuru, T.~G., Koyama, K., \& Uchiyama, H.\ 2013, \pasj, 65, 33

\bibitem[Sanders et al.(2022)]{Sanders2022_MNRAS}
Sanders, J. L., Matsunaga, N., Kawata, D., Smith, L. C., Minniti, D., \& Lucas, P. W.\ 2022, \mnras, 517, 257

\bibitem[Sawada \& Koyama(2012)]{Sawada2012_PASJ}
Sawada, M., \& Koyama, K.\ 2012, \pasj, 64, 81


\bibitem[Shipman et al.(2025)]{Shipman2025_JATIS}
Shipman, R.~F., Kitamoto, S., Wolfs, R., et al.\ 2025, J. Astron. Telesc. Instrum. Syst., 11, 042021

\bibitem[Smith et al.(2001)]{Smith2001_ApJ}
Smith, R.~K., Brickhouse, N.~S., Liedahl, D.~A., \& Raymond, J.~C.\ 2001, \apj, 556, L91


\bibitem[Tarter, Tucker, \& Salpeter(1969)]{Tarter1969_ApJ}
Tarter, C.~B., Tucker, W.~H., \& Salpeter, E.~E.~1969, \apj, 156, 943

\bibitem[Tashiro et al.(2025)]{Tashiro2025_PASJ}
Tashiro, M., Kelley, R., Watanabe, S., et al.\ 2025, \pasj, 77, S1

\bibitem[Terada et al.(2026)]{Terada2026_ApJ}
Terada, Y., Mori, K., Hayashi, T., et al.\ 2026, \apj, 1002, 196

\bibitem[Tsuboi, Handa, \& Ukita(1999)]{Tsuboi1999_ApJS}
Tsuboi, M., Handa, T., \& Ukita, N.~1999, \apjs, 120, 1

\bibitem[Tsunemi, \& Enoguchi(2004)]{Tsunemi2004_proc}
Tsunemi, H., \& Enoguchi, H.\ 2004, Advances in Space Research, 33, 4, 416

\bibitem[Uchida et al.(2012)]{Uchida2012_PASJ}
Uchida, H., Koyama, K., Yamaguchi, H., et al.\ 2012, \pasj, 64, 141

\bibitem[Uchida et al.(2025)]{Uchida2025_PASJ}
Uchida, H., Mori, K., Tomida, H., et al.\ 2025, \pasj, 77, S23

\bibitem[Uchiyama et al.(2013)]{Uchiyama2013_PASJ}
Uchiyama, H., Nobukawa, M., Tsuru, T.~G., \& Koyama, K.\ 2013, \pasj, 65, 19

\bibitem[Verner et al.(1996)]{Verner1996_ApJ}
Verner, D.~A., Ferland, G.~J., Korista, K.~T., \& Yakovlev, D.~G.\ 1996, \apj, 465, 487

\bibitem[Wada et al.(2017)]{Wada2017_PASJ}
Wada, Q., Tsujimoto, M., Ebisawa, K., \& Hayashi, T.\ 2017, \pasj, 69, 10

\bibitem[Warwick(2014)]{Warwick2014_MNRAS}
Warwick, R.~S.\ 2014, \mnras, 445, 66



\bibitem[Xu, Wang, \& Li(2016)]{Xu2016_ApJ}
Xu, X.-J., Wang, Q.~D., \& Li, X.-D.\ 2016, \apj, 818, 136

\bibitem[Yamaguchi(2020)]{Yamaguchi2020_AN}
Yamaguchi, H.\ 2020, Astronomische Nachrichten, 341, 150

\bibitem[Yamauchi et al.(1990)]{Yamauchi1990_ApJ}
Yamauchi, S., Kawada, M., Koyama, K., Kunieda, H., Tawara, Y., \& Hatsukade, I.\ 1990, \apj, 365, 532

\bibitem[Yamauchi \& Koyama(1993)]{Yamauchi1993_ApJ}
Yamauchi, S., \& Koyama, K.\ 1993, \apj, 404, 620

\bibitem[Yamauchi et al.(2009)]{Yamauchi2009_PASJ}
Yamauchi, S., Ebisawa, K., Tanaka, Y., Koyama, K., Matsumoto, H., Yamasaki, N.~Y., Takahashi, H., \& Ezoe, Y.\ 2009, \pasj, 61, S225



\end{thebibliography}

\end{document}